\documentclass[12pt]{article}
\usepackage{graphicx} 
\usepackage{amsmath}
\usepackage{amssymb}
\usepackage{slashed}
\usepackage{hyperref}
\usepackage{cite}
\usepackage{xcolor}
\usepackage{subcaption}
\usepackage{comment}
\usepackage{multirow}
\usepackage{soul}
\usepackage{booktabs}
\usepackage[table]{xcolor}
\usepackage{dcolumn}
\definecolor{groupgrey}{gray}{0.92}
\newcolumntype{Y}{D{.}{.}{2.3}}                            
\newcolumntype{G}{>{\columncolor{groupgrey}}D{.}{.}{2.3}}  
\newcommand{\tg}[1]{\multicolumn{1}{>{\columncolor{groupgrey}}c}{#1}}    
\newcommand{\tw}[1]{\multicolumn{1}{c}{#1}}       
\makeatletter
\newcommand{\overleftrightsmallarrow}{\mathpalette{\overarrowsmall@\leftrightarrowfill@}}
\newcommand{\overrightsmallarrow}{\mathpalette{\overarrowsmall@\rightarrowfill@}}
\newcommand{\overleftsmallarrow}{\mathpalette{\overarrowsmall@\leftarrowfill@}}
\newcommand{\overarrowsmall@}[3]{%
	\vbox{%
		\ialign{%
			##\crcr
			#1{\smaller@style{#2}}\crcr
			\noalign{\nointerlineskip}%
			$\m@th\hfil#2#3\hfil$\crcr
		}%
	}%
}
\def\smaller@style#1{%
	\ifx#1\displaystyle\scriptstyle\else
	\ifx#1\textstyle\scriptstyle\else
	\scriptscriptstyle
	\fi
	\fi
}
\makeatother
\newcommand{\gosam}{\texttt{GoSam}}
\newcommand{\lrarrow}[1]
{\overleftrightsmallarrow{#1}}

\newcommand{\pt}{p_{t}}
\newcommand{\pth}{p_{t,h}}
\newcommand{\ptz}{p_{t,Z}}
\newcommand{\mzh}{M_{Zh}}
\newcommand{\mt}{m_t}
\newcommand{\mh}{m_h}
\newcommand{\mz}{m_Z}
\newcommand{\mw}{m_W}
\newcommand{\POWHEG}{{\texttt{POWHEG-BOX}}}
\begin{document}

\title{\vspace{-2cm}\rightline{\small COMETA-2026-55, IPPP/26/101, KA-TP-49-2026, P3H-26-113, TTP26-051}\vspace{1cm}$Zh$ production in gluon fusion at NLO QCD in SMEFT}

\author{
  Benjamin Campillo$^{a,g}$, 
   Ramona Gr\"ober$^{b}$,
  Gudrun Heinrich$^{a}$,
  \\
  Stephen Jones$^{c}$,
  Matthias Kerner$^{a}$,
  Marco Vitti$^{d,e,f}$
  \\[1mm]
  {\small\it (a) Institute for Theoretical Physics, KIT, 76131 Karlsruhe, Germany }
  {\small\it }
  \\
  {\small\it (b) Dipartimento di Fisica e Astronomia ``G.~Galilei'', Universit\`a di Padova} \\
{\small\it and INFN, Sezione di Padova, Padova, Italy}
\\
{\small\it (c) Institute of Particle Physics Phenomenology, Durham University, Durham, UK}
\\
  {\small\it (d) Institute for Theoretical Particle Physics, KIT, 76131 Karlsruhe, Germany}
\\
  {\small\it (e) Institut f{\"u}r Astroteilchenphysik,
    Karlsruhe Institute of Technology (KIT),}\\
  {\small\it Hermann-von-Helmholtz-Platz 1, 76344 Eggenstein-Leopoldshafen, Germany}
  \\
  {\small\it (f) Dipartimento di Fisica e Astronomia ``A.~Righi'', Università di Bologna} \\
{\small\it and INFN, Sezione di Bologna, via
Irnerio 46, I-40126 Bologna, Italy}
\\
{\small\it (g) Department of Physics and Astronomy, Ghent University, 9000 Ghent, Belgium}
}
\date{}
\maketitle

\begin{abstract}
 We compute the NLO QCD corrections to the loop-induced $gg\to Zh$ process including the leading CP-conserving dimension-six operators in the Standard Model Effective Field Theory (SMEFT).
 The chromomagnetic operator is included in our calculation using both the Kreimer and the Breitenlohner--Maison--'t\,Hooft--Veltman schemes, which are found to agree after appropriate Slavnov--Taylor restoring counter\-terms are introduced.
  We discuss the impact of SMEFT operators on the total cross section and on differential observables and study the stability of the higher-order corrections.
  We find that the corrections and top-quark mass scheme dependence in the SMEFT can differ substantially from the Standard Model.
  Our calculation is implemented in the public \POWHEG{} framework, allowing users to produce both Standard Model and SMEFT results with user-selected Wilson coefficients.
 \end{abstract}

\newpage

\section{Introduction}

The production of a Higgs boson in association with a $Z$ boson is an important process at the LHC. It is the ``golden channel" for the determination of the bottom-quark Yukawa coupling~\cite{ATLAS:2023jdk,CMS:2026fsx} and a promising process for constraining the Yukawa coupling of the charm quark~\cite{ATLAS:2024yzu, CMS:2019hve}.

Relative to the dominant Drell--Yan-like process, $q\bar{q}\to Zh$, the gluon fusion channel first appears at ${\cal O}(\alpha_s^2)$ \cite{Dicus:1988yh,Kniehl:1990iva}, however, the contribution can become as high as 14\% of the total cross section due to the enhanced gluon luminosity at the LHC. 
The scale uncertainties of the $gg\to Zh$ process at leading order (LO) are larger than 20\% and the scale bands do not overlap with the NLO result. Therefore, the gluon channel
contributes significantly to the uncertainty budget for $Zh$ production, in particular when considering boosted Higgs bosons~\cite{Englert:2013vua}, where $Vh$ production starts to dominate over Higgs production via gluon fusion~\cite{Becker:2020rjp}. On the other hand, the quark-initiated channel is known very precisely: up to N$^3$LO in the strong
coupling at the total cross section level~\cite{Baglio:2022wzu} and up to NNLO differentially~\cite{Ferrera:2014lca,Campbell:2016jau}, building on earlier work~\cite{Han:1991ia,Brein:2003wg,Brein:2012ne,Harlander:2018yio}. 
Electroweak corrections at NLO are also known~\cite{Ciccolini:2003jy,Denner:2011id} and are implemented in the code \texttt{HAWK}~\cite{Denner:2014cla}.

At the High-Luminosity LHC, the anticipated statistical uncertainties will be small enough such that percent-level theory uncertainties are required~\cite{Cepeda:2019klc}. It is therefore crucial to include the NLO QCD corrections to $gg\to Zh$.
These corrections are challenging due to the presence of multi-scale two-loop integrals, which are not available in analytic form. 
Therefore, the NLO QCD corrections have first been calculated in the heavy top limit (HTL) in Ref.~\cite{Altenkamp:2012sx} and supplemented by a large top mass expansion (LME) in Ref.~\cite{Hasselhuhn:2016rqt}. These calculations were further refined by expansions in the high-energy limit~\cite{Davies:2020drs,Davies:2025out}. Including also expansions around the forward limit~\cite{Bonciani:2018omm} led, in combination with Pad\'e approximants, to coverage of the whole phase space~\cite{Alasfar:2021ppe,Bellafronte:2022jmo,Degrassi:2022mro,Davies:2025out}.  
Results based on an expansion in external masses are also available~\cite{Wang:2021rxu}, as well as results based on resummation~\cite{Das:2025qym,Das:2025wbj}.
Exact two-loop amplitudes have been calculated numerically in Ref.~\cite{Chen:2020gae}. In Ref.~\cite{Chen:2022rua} the numerical results from Ref.~\cite{Chen:2020gae} and the high-energy
expansion of Ref.~\cite{Davies:2020drs} have been combined to achieve NLO results that have excellent accuracy over the whole phase space and allow one to study the top-quark-mass renormalisation scheme uncertainty in the high-energy limit. A comparison of the available results for $gg\to Zh$ at NLO QCD has led to the recommendations of Ref.~\cite{CampilloAveleira:2025rbh} for the inclusive cross section. A public code including the NLO QCD corrections is also available within the \texttt{ggxy-POWHEG} framework~\cite{Davies:2025qjr},  including off-shell effects from $Z$-boson decays\cite{Davies:2026uxl}, see also \cite{Zhang:2026nse}.
Recently, first steps towards the three-loop virtual corrections in the LME have been achieved~\cite{Davies:2025otz}.

The loop-induced nature and interference structure of the $gg\to Zh$ amplitude turn the process into a sensitive probe for new physics \cite{Englert:2016hvy}.
For example, the amplitude, dominated by top-quark loops but also containing Higgs couplings to electroweak bosons, offers the possibility of studying both anomalous Higgs-fermion couplings and anomalous Higgs-gauge boson interactions. Such anomalous couplings can be studied in a consistent framework provided by the Standard Model Effective Field Theory (SMEFT) \cite{BUCHMULLER1986621,Grzadkowski:2010es,Brivio:2017vri,Isidori:2023pyp}, which we adopt in this paper. 

First analyses of SMEFT operators involving the top quark in $gg\to Zh$ have appeared in Refs.~\cite{BessidskaiaBylund:2016jvp, Englert:2016hvy}, and SMEFT corrections to $gg \to Zh$ at LO in QCD were also implemented in studies of $pp \to Zh$ at NNLO accuracy,
 including the matching to parton showers~\cite{Gauld:2023gtb}. The dimension-6 operators contributing to the quark-initiated channel, $q\bar{q}\to HZ$, have been implemented in the code \texttt{HZ\_smeft} within the \POWHEG{} framework, including NLO QCD corrections and parton shower matching~\cite{Alioli:2018ljm}.
The helicity amplitudes for $gg \to Zh$ with dimension-six operators were derived in Ref.~\cite{Rossia:2023hen} at LO in the high-energy limit, complemented by CP-odd operators in Ref.~\cite{Rossia:2024rfo}. 
The NLO QCD effects have partially been included in Ref.~\cite{Rossia:2023hen} using 0 + 1 jet merged samples.
This approximation works well in the Standard Model for values of the $Z$-boson transverse momentum in the range $p_{t,Z} \gtrsim 600\ \mathrm{GeV}$, where real emission provides the dominant contribution to the NLO corrections.
However, it provides a poor description of the total cross section and the distribution for smaller $p_{t,Z}$.
The $p_{t,Z} \lesssim 600\ \mathrm{GeV}$ region is relevant not only for experimental analyses at the LHC, but also because the EFT approach is only justified for moderate $p_{t,Z}$ under the typical assumption that the energy scale of new physics is $\mathcal{O}(1)$ TeV.
The merged approximation is also less justified for SMEFT scenarios in which the real emission corrections are suppressed relative to the Standard Model.

In this work, we present an event generator for $gg\to Zh$ that leverages the existing results for the SM~\cite{CampilloAveleira:2025rbh} to include NLO QCD corrections for the leading SMEFT operators at dimension six. This enables a more reliable description of the SMEFT corrections in all regions of the phase space, while retaining full dependence on the parameters of the theory. In particular, as the virtual corrections are based on Ref.~\cite{Degrassi:2022mro} where the top-quark mass dependence is analytic, we are able to study the dependence of the predictions on the top-quark mass renormalisation scheme in combination with SMEFT for the first time.
We provide our implementation as a public code, \texttt{ggHZ\_SMEFT}, within the \POWHEG{} framework. The code is available at \url{https://gitlab.com/POWHEG-BOX/V2/User-Processes/ggHZ_SMEFT}

The rest of the paper is structured as follows. In Section~\ref{sec:smeft} we define the SMEFT contributions we are interested in and we discuss how they enter in the predictions for $gg\to Zh$ at NLO QCD. We also comment on the gauge invariance of the contribution of the chromomagnetic operator when a non-anticommuting $\gamma_5$ is used.  In Section~\ref{sec:pwhg_impl} we provide details on the implementation of our analytic results in the \POWHEG{} framework, and on the usage of the associated code. We present results in Section~\ref{sec:results}, showing how variations of the relevant Wilson coefficients in an illustrative scenario can lead to deviations from the SM cross section at the differential and inclusive level. We also study the impact of the top-mass-scheme uncertainty before concluding in Section~\ref{sec:concl}. Appendix~\ref{app:STrestoration} includes details on the derivation of the symmetry-restoring counterterms required for the chromomagnetic contribution.

\section{SMEFT framework}
\label{sec:smeft}
 For our analysis, we will consider the following SMEFT operators in the Warsaw basis~\cite{Grzadkowski:2010es}
\begin{equation}
\begin{split} 
\mathcal{O}_{\varphi q}=(i\varphi^{\dagger}\lrarrow{D}_\mu \varphi)(\bar{q}_R\gamma^{\mu}q_R)\,,\quad \mathcal{O}_{\varphi Q}^{(1)}= (i\varphi^{\dagger}\lrarrow{D}_\mu \varphi)(\bar{Q}_L\gamma^{\mu}Q_L)\,,\\
 \mathcal{O}_{\varphi Q}^{(3)}= (i\varphi^{\dagger}\lrarrow{D}_\mu^I \varphi)(\bar{Q}_L \tau^I\gamma^{\mu}Q_L)\,, \quad
\mathcal{O}_{t \varphi}=\varphi^{\dagger}\varphi(\bar{Q}_L\tilde{\varphi}t_R) + \text{h.c.}\,,\\
\mathcal{O}_{\varphi D}=\left(\varphi^{\dagger}D_{\mu}\varphi\right)^* \left(\varphi^{\dagger}D^{\mu}\varphi\right)\, \quad
\mathcal{O}_{\varphi \Box}=(\varphi^{\dagger}\varphi)\Box (\varphi^{\dagger}\varphi)\,,\\
\mathcal{O}_{tG}= \bar{Q}_L \sigma^{\mu \nu}  T^a G^a_{ \mu \nu} \tilde{\varphi} t_R + \text{h.c.}  \,, \quad \mathcal{O}_{\varphi G}=\varphi^{\dagger}\varphi G^a_{\mu\nu}G^{a, \mu\nu}\, , \label{eq:operators}
\end{split}
\end{equation}
where $\varphi$ is the Higgs doublet of the SM, $\tilde{\varphi}_i=\epsilon_{ij}\varphi^{\dagger, j}$ (with $\epsilon_{12}=+1$) and 
\begin{align}
\left(  \, \varphi^\dagger \lrarrow{D}_\mu \varphi \right)  &= \varphi^\dagger (D_\mu \varphi ) -  (D_\mu \varphi )^\dagger \varphi  , \\ 
\left( \, \varphi^\dagger \lrarrow{D}_\mu ^I \varphi \right)  &=  \varphi^\dagger \tau^I (D_\mu \varphi ) -  (D_\mu \varphi )^\dagger \tau^I \varphi. 
\end{align}
The fields $q_R$ and $Q_L$ refer to a right-handed singlet or left-handed quark doublet, respectively, including all generations, whereas the Yukawa-like operator $\mathcal{O}_{t \varphi}$ involves only third-generation quark fields. The gluon field strength tensor is defined as $G^a_{\mu \nu}$, $\tau^I$ denote the Pauli matrices and $T^a$ the SU(3) generators, and $\sigma^{\mu \nu} = i/2 [\gamma^\mu, \gamma^\nu]
$. The conventions for the covariant derivative follow the ones of {\texttt{SmeftFR}~\cite{Dedes:2023zws}.
We do not consider CP-violation, which means that we assume that the coefficient in front of $\mathcal{O}_{t \varphi}$ is real and that we do not use any CP-violating operators. We do not include effects due to renormalisation-group running for the Wilson coefficients. Furthermore, we assume that the underlying UV-complete theory is a renormalisable, weakly interacting theory, which implies that certain operators cannot be generated at tree level~\cite{Arzt:1993gz, Arzt:1994gp, Einhorn:2013kja, Buchalla:2022vjp}. Concretely, this means that the loop-generated operators, $\mathcal{O}_{tG}$ and $\mathcal{O}_{\varphi G}$, come with an implicit suppression factor of $1/(16\pi^2)$ and their insertion into a one-loop diagram is counted as a two-loop contribution. The remaining operators in Eq.~\eqref{eq:operators} are potentially tree-generated~\cite{Isidori:2023pyp}, and we assume that they do not come with a loop suppression factor.

\par

\begin{figure}[t]
    \centering
    \begin{subfigure}{0.31\textwidth}
    \centering
        \includegraphics[width=0.9\textwidth]{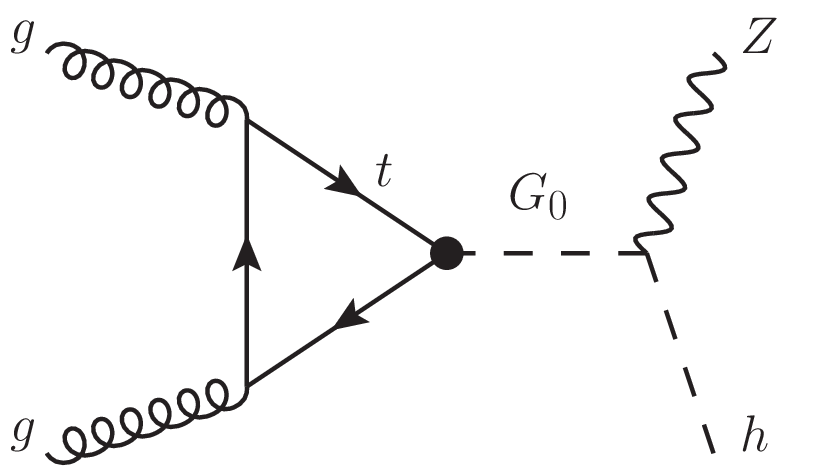}
        \caption{}
        \label{fig:tri}
    \end{subfigure}
    \begin{subfigure}{0.31\textwidth}
    \centering
        \includegraphics[width=0.9\textwidth]{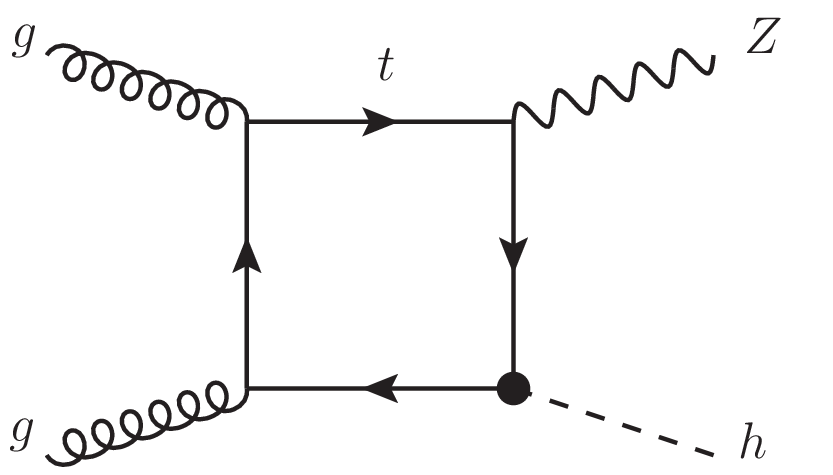}
        \caption{}
        \label{fig:box}
    
    \end{subfigure}
    \begin{subfigure}{0.31\textwidth}
    \centering
        \includegraphics[width=0.9\textwidth]{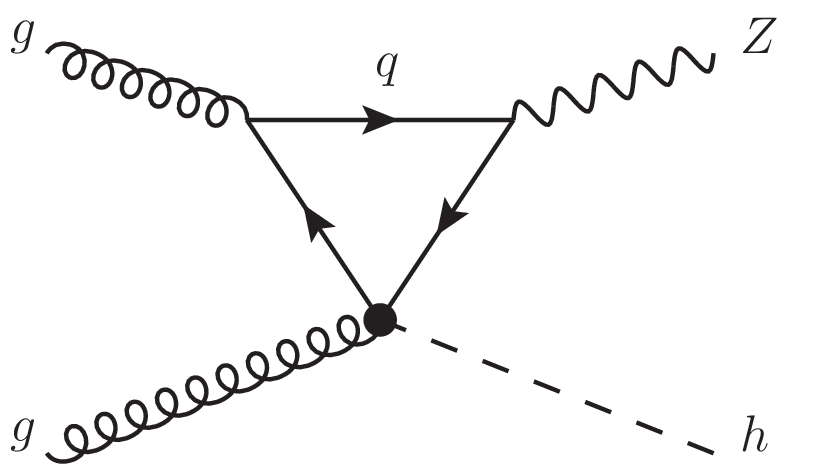}
        \caption{}
        \label{fig:tri}
    \end{subfigure}\\
    \begin{subfigure}{0.31\textwidth}
    \centering
        \includegraphics[width=0.9\textwidth]{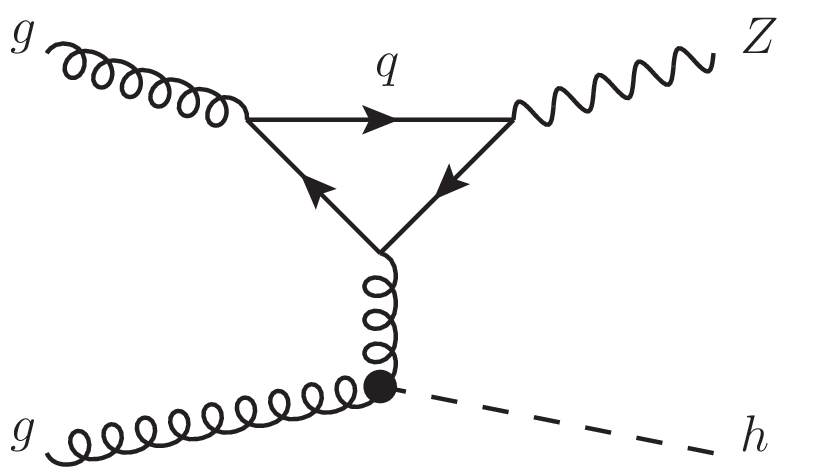}
        \caption{}
        \label{fig:box}
    \end{subfigure}
    \begin{subfigure}{0.31\textwidth}
    \centering
        \includegraphics[width=0.9\textwidth]{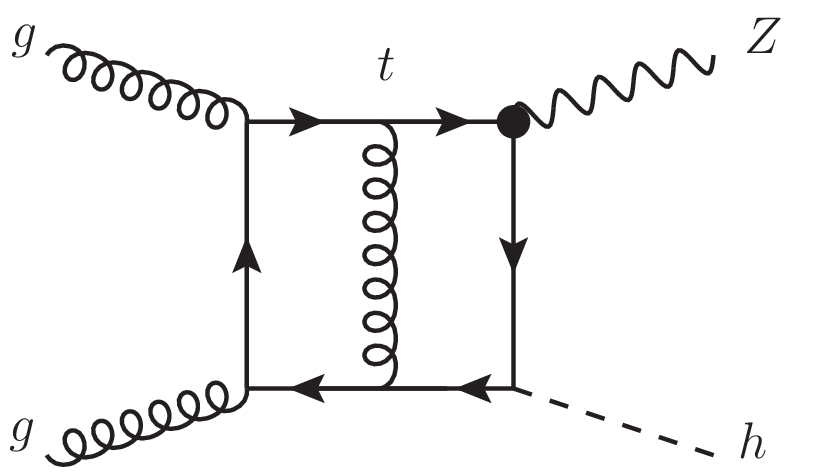}
        \caption{}
        \label{fig:tri}
    \end{subfigure}
    \begin{subfigure}{0.31\textwidth}
    \centering
        \includegraphics[width=1.1\textwidth]{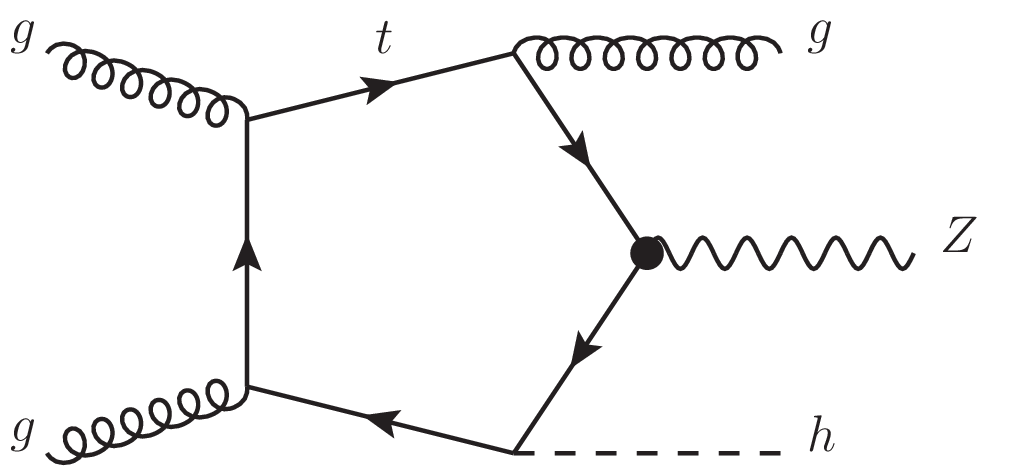}
        \caption{}
        \label{fig:tri}
    \end{subfigure}
    \caption{Representative Feynman diagrams for the SMEFT contributions to $gg \to Zh$. The black dots represent the insertion of a dimension-six operator from Eq.~\eqref{eq:operators}. 
    } 
    \label{fig:ggzhdiags}
\end{figure}

In this work, we implement higher-order corrections that can be understood as contributions to multiple (perturbative) expansions, specifically in the following parameters: the strong coupling constant, $g_s$; inverse powers of the new-physics scale, $\Lambda$; loop factors defined as $L=1/(16 \pi^2)$. As a consequence, we can classify different contributions to the amplitude according to the corresponding powers of the relevant parameters,
\begin{align}
    \mathcal{M} = \sum_{i,j,k} (g_s)^i (L)^j \left(\frac{1}{\Lambda^2}\right)^k \mathcal{M}^{(i,j,k)}.
\end{align}
Using this classification, the amplitude for $gg \to Zh$ including the SMEFT dimension-six operators of Eq.\eqref{eq:operators} at LO in QCD can be expressed as
\begin{equation}
\label{eq:MsmeftLO}
    \mathcal{M}_{ggZh}^\text{SMEFT, LO} =  g_s^2 L \mathcal{M}^{(2,1,0)} + \frac{g_s^2 L}{\Lambda^2}~\mathcal{M}^{(2,1,1)},
\end{equation}
where the loop-induced SM contribution at LO QCD is denoted as $\mathcal{M}^{(2,1,0)}$; the contribution of the leading, potentially tree-generated SMEFT operators is denoted as $\mathcal{M}^{(2,1,1)}$ (example diagrams are shown in Figure~\ref{fig:ggzhdiags}(a) and (b)). If NLO QCD and loop-suppressed SMEFT corrections are included to the leading operators up to dimension six, the amplitude is then written as
\begin{equation}
\begin{aligned}
    \mathcal{M}_{ggZh}^\text{SMEFT, NLO} &= \mathcal{M}_{ggZh}^\text{SMEFT, LO} + g_s^4 L^2\mathcal{M}^{(4,2,0)} + \frac{g_s^4 L^2}{\Lambda^2}~\mathcal{M}^{(4,2,1)} \\
    & +\frac{g_s L^2}{\Lambda^2}~\mathcal{M}^{(1,2,1)}
    +\frac{g_s^2 L^2}{\Lambda^2}~\mathcal{M}^{(2,2,1)} ,
\end{aligned}
\label{eq:MsmeftNLO}
\end{equation}
where $\mathcal{M}^{(4,2,0)}$ corresponds to the virtual QCD corrections in the SM.
The term $\mathcal{M}^{(4,2,1)}$ represents the subleading contributions coming from potentially tree-generated operators that are inserted in genuine two-loop diagrams (see Figure~\ref{fig:ggzhdiags}(e)). Therefore, the latter represent the virtual QCD corrections to the leading dimension-six operators, and they constitute the new results presented in this paper. 
The contribution of the loop-generated operators\footnote{Following the Warsaw basis conventions, we absorb powers of $g_s$ into the Wilson coefficients of $\mathcal{O}_{tG}$ and $\mathcal{O}_{\varphi G}$, namely they enter in the amplitude with a factor $g_s^0$.} $\mathcal{O}_{tG}$ (see Figure~\ref{fig:ggzhdiags}(c)) and $\mathcal{O}_{\varphi G}$ (see Figure~\ref{fig:ggzhdiags}(d)) corresponds to $\mathcal{M}^{(1,2,1)}$ and $\mathcal{M}^{(2,2,1)}$, respectively.
Finally, in order to achieve NLO QCD accuracy in the SMEFT prediction, we include the contribution of real-emission diagrams like the one in Figure~\ref{fig:ggzhdiags}(f), where dimension-six operators are also inserted. 
In principle, additional subleading effects from four-quark operators would contribute to $\mathcal{M}^{(2,2,1)}$ via two-loop diagrams. Studies of these operators in similar Higgs processes~\cite{DiNoi:2023ygk, Heinrich:2023rsd} have shown that they have a nontrivial interplay with the chromomagnetic operator, $\mathcal{O}_{tG}$, as the Wilson coefficient of the latter could require a finite renormalisation to account for $\gamma_5$-scheme-dependent contributions from the four-quark operators. A study of this interplay in the context of $gg\to Zh$ would demand a new calculation in (at least) two $\gamma_5$ schemes, which we defer to future work.  

The virtual QCD corrections from the operators of Eq.~\eqref{eq:operators} do not require the computation of any two-loop diagrams beyond the ones of the SM calculation.  This can be understood as follows:
\begin{itemize}
    \item The insertion of the operator $\mathcal{O}_{t \varphi}$ leads to an overall rescaling of the Yukawa coupling in the box-type diagrams in the SM, as in Figure~\ref{fig:ggzhdiags}~(b).
    \item The operators $\mathcal{O}_{\varphi Q}^{(1)}$, $\mathcal{O}_{\varphi Q}^{(3)}$ and $\mathcal{O}_{\varphi q}$ where $q=t,b$, produce new Lorentz structures: they modify the $Z$ boson couplings to the top and bottom quarks coming with left- or right-handed projectors. Since only the axial parts of the couplings contribute to $gg\to Zh$ production due to Furry's theorem, for the box diagrams, this results solely in an overall rescaling with respect to the SM.
    For the triangle diagrams, the situation is more involved: as discussed in Ref.~\cite{Altenkamp:2012sx}, in the SM only the longitudinal part of the $Z$ boson propagator contributes, due to the Landau--Yang theorem. In the Landau gauge, the $Z$ propagator is transverse and hence the $Z$ exchange diagram vanishes. Only the Goldstone exchange diagram remains in the SM in Landau gauge. In SMEFT this diagram would be modified by $\mathcal{O}_{\varphi Q}^{(1)}$, $\mathcal{O}_{\varphi Q}^{(3)}$ and $\mathcal{O}_{\varphi t}$, giving rise to new Lorentz structures such as $\slashed{p}_G$ where $p_G$ denotes the Goldstone momentum. On the other hand,  new triangle structures arise, with an effective contact interaction between a quark, an anti-quark, a Higgs boson and a $Z$ boson. As shown in Ref.~\cite{Rossia:2023hen} at LO, the two contributions exactly cancel. This cancellation happens between the exchange and contact triangle diagrams due to the Lorentz structures of the involved amplitudes and hence holds also at NLO QCD. We note that, if this was not the case, anomaly cancellation would not take place, i.e.~bottom and top diagrams -- even in the massless limit --  would lead to different contributions to the triangle-type diagrams due to different Wilson coefficients in these couplings.
    
    \item The operators $\mathcal{O}_{\varphi D}$ and $\mathcal{O}_{\varphi \Box}$ modify the Higgs boson and Goldstone boson couplings by a rescaling factor, not introducing any Lorentz structure different from the SM. However, they do lead to contributions that depend differently on the momenta of the involved bosons for $\mathcal{O}_{\varphi D}$ in the triangle diagrams, since the Goldstone--Higgs--$Z$ couplings get modified~\cite{Dedes:2017zog}. Since this does not involve the loop diagrams, but just the external particles, the modification due to this contribution can be obtained by appropriate contraction of the involved Lorentz structures. In particular, one obtains that in the Goldstone diagrams the contribution of $\mathcal{O}_{\varphi D}$ cancels between the modified Goldstone--Higgs--$Z$ diagram and the Goldstone--top coupling.
    \item 
    The contribution of $\mathcal{O}_{\varphi G}$ can be obtained analytically via a replacement in the SM double-triangle diagrams at NLO QCD, in which the top-quark-mediated interaction between an on-shell gluon, an off-shell gluon and the external Higgs boson is replaced by an effective  Higgs--gluon--gluon coupling, as shown in Figure~\ref{fig:ggzhdiags}~(d).  \\
    We verified that other bosonic operators of the same class as $\mathcal{O}_{\varphi G}$, such as $\mathcal{O}_{\varphi W}$, $\mathcal{O}_{\varphi WB}$ or $\mathcal{O}_{\varphi B}$, give an overall vanishing contribution at LO QCD. These operators enter in the triangle-like diagrams, and they either modify the $ZZh$ coupling or introduce a new $\gamma Z h$ vertex, never affecting the triangle loop. As a consequence, one can apply Furry's or Landau--Yang theorem again and ensure that these operators do not contribute to the virtual corrections.
    \item Operators that modify couplings between the $Z$ boson and light quarks give a vanishing contribution at LO QCD. They enter, however, in the double triangle diagrams in the virtual corrections and in a class of real-emission diagrams (related to the $gg \to Zhg$ amplitudes as in Figure~\ref{fig:ggzhdiags}(f)) that contribute to the NLO QCD corrections. 
\end{itemize}

We want to add a brief discussion on the treatment of $\gamma_5$ in the derivation of our results. The NLO QCD corrections to the SM amplitude, which are implemented in this work as detailed in Section~\ref{sec:pwhg_impl}, were obtained\footnote{The treatment of $\gamma_5$ was checked in Ref.~\cite{Alasfar:2021ppe} via an independent calculation in the LME working in 4 dimensions, employing the Background Field Method and using Pauli--Villars regularization~\cite{Degrassi:2011vq}.} in the \emph{Larin} scheme~\cite{Larin:1993tq}, which is then used in the results for the dimension-six operators mentioned above (being relevant only for $\mathcal{M}^{(4,2,1)}$ in Eq.~\eqref{eq:MsmeftNLO}). 
However, the contribution of $\mathcal{O}_{tG}$ requires additional care, because in this case the well-known ambiguities of traces with an odd number of $\gamma_5$ in Dimensional Regularization manifest themselves already at LO in QCD, and thus cannot be removed in the same way as in the Larin scheme. Therefore, we performed the calculation in both the \emph{Kreimer} scheme~\cite{Kreimer:1989ke, Korner:1991sx} and the \emph{Breitenlohner--Maison--'t\,Hooft--Veltman} (BMHV) scheme~\cite{THOOFT1972189,Breitenlohner:1977hr}. The Kreimer scheme leads directly to a gauge-invariant result when the reading point for traces with an odd number of $\gamma_5$ is chosen at the dimension-six operator insertion (see e.g.~Ref.~\cite{Born:2026xkr}). On the other hand, the result in the BMHV scheme must be fixed via a finite counterterm that restores the validity of the Slavnov-Taylor identities and then leads to complete agreement with the Kreimer scheme. A similar issue connected to the use of a non-anticommuting $\gamma_5$ in an EFT calculation for quark-induced $Zh$ production has been observed in Ref.~\cite{Ahmed:2020kme}. The derivation of the symmetry-restoring counterterm for our amplitude is discussed in Appendix~\ref{app:STrestoration}. Here we mention that the counterterm is included in the \texttt{UFO} file used by \gosam{}, which was generated with the help of \texttt{SmeftFR}~\cite{Dedes:2023zws}, and that the BMHV result was checked against an analytic calculation using \texttt{FeynArts}~\cite{Hahn:2000kx} and \texttt{FeynCalc}~\cite{Mertig:1990an,Shtabovenko:2016sxi,Shtabovenko:2020gxv,Shtabovenko:2023idz}.

\section{Implementation into POWHEG}
\label{sec:pwhg_impl}
In this section we summarise the \POWHEG{} implementation used throughout this work.  As discussed in the previous section, the knowledge of the SM virtual corrections is sufficient to derive the corresponding dimension-six effects associated to $\mathcal{M}^{(4,2,1)}$ in Eq.\eqref{eq:MsmeftNLO}. Therefore, part of the present section consists in a review of the implementation of the NLO QCD corrections in the SM. The latter has been compared in detail with the results of Refs.~\cite{Chen:2022rua, Degrassi:2022mro} for the inclusive cross section to produce recommendations in the framework of the LHC Higgs Working Group \cite{CampilloAveleira:2025rbh}. We also describe the modification of the SM results needed to account for the SMEFT effects.
\subsection{Virtual corrections}
The virtual corrections are divided into triangle topologies, box topologies, and double-triangle topologies, which are implemented in different ways.
For the triangles, in the Landau gauge, the full contribution is given by the Goldstone diagrams, whose NLO QCD-corrected contributions have been adapted from pseudo-scalar Higgs production from Ref.~\cite{Aglietti:2006tp} and using the routines of Ref.~\cite{Bagnaschi:2011tu}. The results are expressed in terms of harmonic polylogarithms, which are evaluated numerically with \texttt{Chaplin} \cite{Buehler:2011ev}. 
\par
For the box diagrams, we adopt the analytic computation  in the regime of small $\pt$ presented in Ref.~\cite{Alasfar:2021ppe} combined with a high-energy expansion~\cite{Davies:2020drs} via Pad\'e approximants \cite{Bellafronte:2022jmo}. The latter are needed to extrapolate in the narrow region for the Mandelstam invariant $t$ corresponding to $-t/(4\, m_t^2)\approx 1$, where both expansions reach the limit of their validity. Accordingly, for $-t/(4 m_t^2)>1$ and $-u/(4 m_t^2)>1$ the Pad\'e approximants from the high-energy expansion are used, otherwise Pad\'e approximants built on the $\pt$ expansion are used.
The analytic results for the $\pt$ expansion are expressed in terms of generalised  polylogarithms evaluated with the help of \texttt{handyG} \cite{Naterop:2019xaf}. In addition, the integral basis involves two elliptic master integrals for which we use the routines of Ref.~\cite{Bonciani:2018uvv}. 
\par
The double-triangle diagrams are products of one-loop integrals and can be expressed completely analytically. 
The routine for the SM virtual corrections, with the exception of some improvements regarding the evaluation of the generalised polylogarithms, has already been used in Ref.~\cite{Degrassi:2022mro}. For the SM, they have been cross-checked in detail with the results of Ref.~\cite{Chen:2020gae}, as presented in Ref.~\cite{CampilloAveleira:2025rbh}.
\par
Due to the fact that the virtual corrections are analytic, it is rather straightforward to modify the various contributions by the SMEFT operators.  In particular, the triangle contributions are modified, both at LO and NLO QCD, via a rescaling by
\begin{equation}\label{eq:TriangleModification}
C_{\triangle}\equiv\left(1+C_{\varphi \Box}\frac{v^2}{\Lambda^2}\right)
\end{equation}
and the box contributions by
\begin{equation}\label{eq:BoxModification}
C_{\Box}\equiv1+\left(C_{\varphi \Box}-\frac{1}{2}C_{\varphi D}-C_{\varphi Q}^{(1)}+C_{\varphi t} + C_{\varphi Q}^{(3)} - C_{t \varphi}\frac{v}{\sqrt{2}m_t} \right)\frac{v^2}{\Lambda^2}\,.
\end{equation}
The double-triangle contribution in which the $Z$-boson couples to a loop of top quarks is also modified by an overall coefficient, $C_{\bowtie,t}$, which is related to the SMEFT Wilson coefficients via $C_{\bowtie,t} = C_{\Box}$, 
whereas the double triangles, where the $Z$ couples to a loop of bottom quarks, are modified by
\begin{equation}\label{eq:BDoubleTriangleModifictation}
    C_{\bowtie,b}\equiv 1+\left[C_{\varphi \Box}-\frac{1}{2}C_{\varphi D}-\frac{v}{\sqrt{2}m_t}C_{t \varphi}-C_{\varphi b}+C_{\varphi Q}^{(1)}+C_{\varphi Q}^{(3)}\right]\frac{v^2}{\Lambda^2}.
\end{equation}
The double triangles with a light-quark loop from one of the first two generations can be obtained by the $b$-quark diagrams with the modification
\begin{equation}\label{eq:LightDoubleTriangleModification}
    C_{\bowtie,q}\equiv\left[-C_{\varphi u}-C_{\varphi d}-C_{\varphi c}-C_{\varphi s}+2C_{\varphi q_1}^{(1)}+2C_{\varphi q_2}^{(1)}\right]\frac{v^2}{\Lambda^2}.
\end{equation}
The diagrams with an effective Higgs--gluon coupling can be obtained by exchanging the form-factor for the $gg\to h$ diagram with a top loop with the new effective vertex.
Finally, the chromomagnetic operator is computed analytically with \texttt{FeynCalc} using \texttt{FeynArts}, where the Feynman rules were generated by \texttt{SmeftFR}~\cite{Dedes:2023zws}.

\subsection{Real corrections}\label{section:Real_correction}
The real radiation corrections are constructed from one-loop diagrams with five external legs, which were computed by \gosam-3.0~\cite{Braun:2025afl} using a UFO
model~\cite{Degrande:2011ua,Darme:2023jdn} generated with the help of {\texttt{SmeftFR}~\cite{Dedes:2023zws}. 
The communication between \POWHEG{} and \gosam{} is automated via the BLHA interface~\cite{Alioli:2013nda}, the infrared subtraction and the phase space integration are handled by \POWHEG{} in the same way as in the SM~\cite{CampilloAveleira:2025rbh}. In the real corrections all operators from Eq.~\eqref{eq:operators} contribute. For the first two generations, the contributions of
$\mathcal{O}_{\varphi q}^{(3)}$ to closed quark loops cancel between the up- and
down-type quarks of each massless doublet, in both the virtual and the real
corrections. These operators therefore contribute only through diagrams in which
the $Z$ boson is radiated from an external quark line, such as
Figure~\ref{fig:ZradiationDiagram}(a). Our implementation provides an option to include or exclude these contributions, and they are excluded in the results presented in the next section. 
The chromomagnetic operator and the bosonic operators of the same class as $\mathcal{O}_{\varphi G}$, such as $\mathcal{O}_{\varphi W}$, $\mathcal{O}_{\varphi WB}$ or $\mathcal{O}_{\varphi B}$, are loop-suppressed and are therefore not included in the real corrections.

\begin{figure}[t]
    \centering
    \begin{subfigure}{0.31\textwidth}
    \centering
        \includegraphics[width=0.9\textwidth]{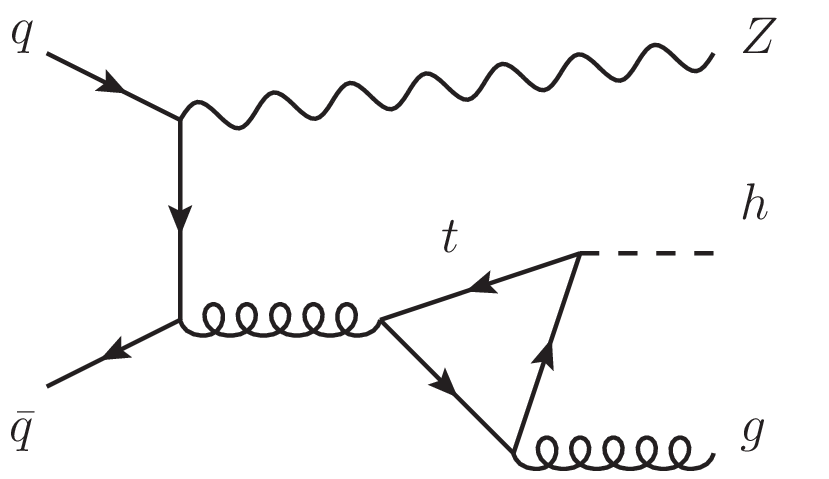}
        \caption{}
        \label{fig:tri}
    \end{subfigure}
    \begin{subfigure}{0.31\textwidth}
    \centering
        \includegraphics[width=0.9\textwidth]{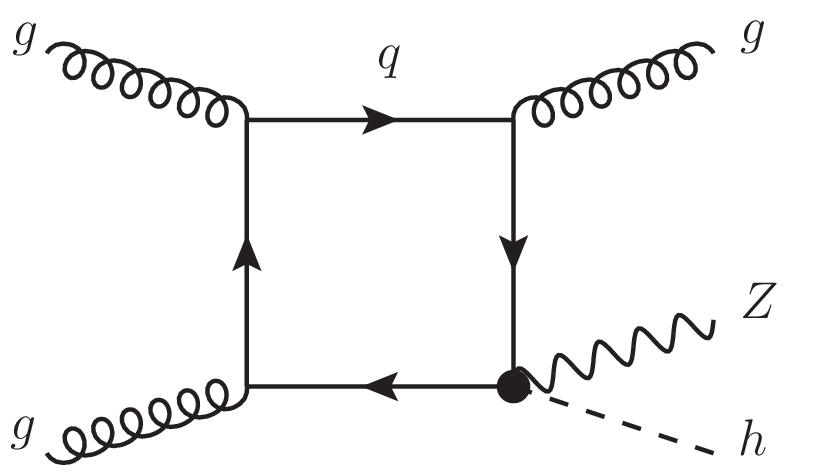}
        \caption{}
        \label{fig:box}
    
    \end{subfigure}
    \begin{subfigure}{0.31\textwidth}
    \centering
        \includegraphics[width=0.9\textwidth]{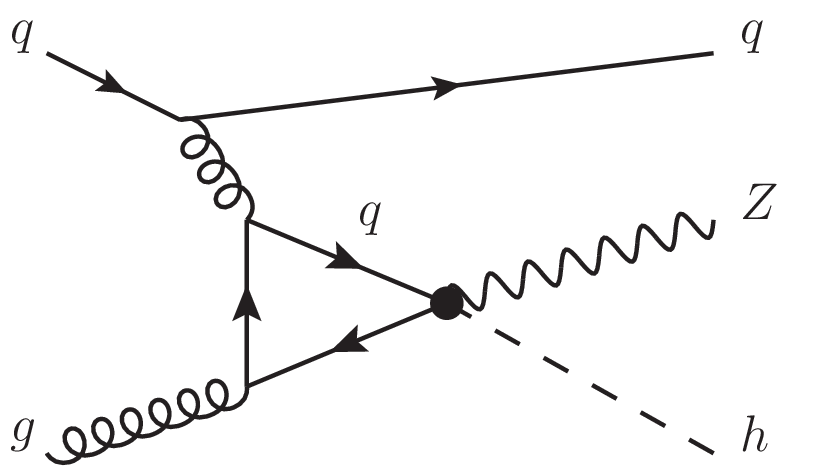}
        \caption{}
        \label{fig:tri}
    \end{subfigure}
    \caption{Example diagrams contributing to the real corrections. Diagram (a) can either be understood as a correction to $q\bar q\to Zh$ or $gg\to Zh$. 
    } 
    \label{fig:ZradiationDiagram}
\end{figure}

\subsection{Renormalisation scheme for the top-quark mass}
The conversion between $\overline{\mathrm{MS}}$-mass  $\overline{\mt}$ and the OS-mass $m_t$ is computed with six active flavours via~\cite{Marquard:2016dcn}
\begin{equation}\label{eq:masses}
\begin{split}
  \frac{\overline{\mt}(\mu_t=\mt)}{\mt} = & 1-0.4244~\alpha_s(\mt)-0.9246~\alpha_s^2(\mt)\\
  &-2.593~\alpha_s^3(\mt)-(8.949\pm0.018)~\alpha_s^4(\mt).
  \end{split}
\end{equation}
For the implementation, we used
{\texttt{CRunDec}}~\cite{Schmidt:2012az,Herren:2017osy}, which further incorporates the computation of $\alpha_s$ with six active flavours from $\alpha_s$ with five active flavours.

\subsection{Installation and usage of the code}
The code is available at
\begin{center}
    \mbox{\url{https://gitlab.com/POWHEG-BOX/V2/User-Processes/ggHZ_SMEFT}}.
\end{center}
It depends on the libraries {\texttt{handyG}}~\cite{Naterop:2019xaf} and {\texttt{chaplin}}~\cite{Buehler:2011ev}, which evaluate generalised and harmonic polylogarithms. Both must be installed and linked before the code is compiled with {\tt make}. The {\texttt{README}} of the repository gives step-by-step installation instructions.

The script {\tt run.sh} in the {\tt testrun} folder automates the runs of the individual \POWHEG{} stages.
The calculation goes through four parallel stages, selected with the flag {\tt parallelstage}. Each stage uses the output of the previous ones, so they must be run in this order:
\begin{description}
 \item[{\tt parallelstage=1}:]
generation of the importance sampling grid for the Monte Carlo integration; 
 \item[{\tt parallelstage=2}:] calculation of the integral for the inclusive cross section and an upper bounding function of the integrand;
 \item[{\tt parallelstage=3}:] upper bounding factors for the generation of radiation are computed;
 \item[{\tt parallelstage=4}:] event generation, i.e. production of {\tt pwgevents-*.lhe} files.
\end{description}
 If the user only wants to produce the histograms defined in \texttt{pwhg\_analysis.f}, but no events, it is sufficient to run the code only up to \texttt{parallelstage=2}.
\subsubsection{Input parameters}

All parameters are set in the \POWHEG{} input card. An example card, {\tt powheg.input-save}, is provided in the {\tt testrun} folder.

\paragraph{Standard Model parameters}
By default the Higgs boson and top-quark masses are $m_h=125$\,GeV and $m_t=172.5$\,GeV, and both widths are set to zero. The bottom quark is treated as massless. The Higgs boson is generated on shell. 
\paragraph{SMEFT parameters}
Table~\ref{tab:powheg_wilson} lists the Wilson coefficients and the keywords that set them in the input card. All coefficients default to zero, which reproduces the SM. The coefficients are dimensionless and enter the Lagrangian as $C_i/\Lambda^2$. The scale $\Lambda$ is set in GeV with {\tt SMEFT\_Lambda} (default: {\tt 1000}).

\begin{table}[htb]
\centering
\renewcommand{\arraystretch}{1.3}
\begin{tabular}{lccccc}
\toprule
 & \multicolumn{3}{c}{bosonic} & \multicolumn{2}{c}{top quark} \\
\cmidrule(lr){2-4}\cmidrule(lr){5-6}
coefficient & $C_{\varphi\Box}$ & $C_{\varphi D}$ & $C_{\varphi G}$ & $C_{t\varphi}$ & $C_{tG}$ \\
keyword     & {\tt CphiBox} & {\tt CphiDeriv} & {\tt CphiG} & {\tt Ctphi} & {\tt CtG} \\
\bottomrule
\end{tabular}

\vspace{1.5em}

\begin{tabular}{l cl cl cl}
\toprule
 & \multicolumn{2}{c}{1st generation} & \multicolumn{2}{c}{2nd generation} & \multicolumn{2}{c}{3rd generation} \\
\cmidrule(lr){2-3}\cmidrule(lr){4-5}\cmidrule(lr){6-7}
left-handed doublet, $(1)$ & $C_{\varphi q_1}^{(1)}$ & {\tt Cphiq11} & $C_{\varphi q_2}^{(1)}$ & {\tt Cphiq21} & $C_{\varphi Q}^{(1)}$ & {\tt CphiQ1} \\
left-handed doublet, $(3)$ & $C_{\varphi q_1}^{(3)}$ & {\tt Cphiq13} & $C_{\varphi q_2}^{(3)}$ & {\tt Cphiq23} & $C_{\varphi Q}^{(3)}$ & {\tt CphiQ3} \\
right-handed up-type       & $C_{\varphi u}$         & {\tt Cphiu}   & $C_{\varphi c}$         & {\tt Cphic}   & $C_{\varphi t}$       & {\tt Cphit}  \\
right-handed down-type     & $C_{\varphi d}$         & {\tt Cphid}   & $C_{\varphi s}$         & {\tt Cphis}   & $C_{\varphi b}$       & {\tt Cphib}  \\
\bottomrule
\end{tabular}
\caption{Wilson coefficients and the corresponding keywords in the input card. All coefficients are zero by default; the new-physics scale $\Lambda$ is set with {\tt SMEFT\_Lambda}.}
\label{tab:powheg_wilson}
\end{table}

\paragraph{Further options}
\begin{description}
 \item[{\tt Zradiation=1}:] includes the contributions in which the $Z$ boson is radiated off an external quark line, see the discussion in Section~\ref{section:Real_correction}.
 \item[{\tt MSBar}:] selects the renormalisation scheme of the top-quark mass:
  \begin{itemize}
    \item {\tt MSBar=0}: OS scheme with the mass $\mt$;
    \item {\tt MSBar=1}: $\overline{\mathrm{MS}}$ scheme with
      $\overline{\mt}(\mu_t)$ evaluated at $\mu_t=\kappa\,\mu_R$, where $\mu_R$ is the
      renormalisation scale of Eq.~\eqref{eq:ZH_SMEFT_num_muf_mur};
    \item {\tt MSBar=2}: $\overline{\mathrm{MS}}$ scheme with
      $\overline{\mt}(\mu_t)$ evaluated at the fixed scale
      $\mu_t=\kappa\,\overline{\mt}(\overline{\mt})$.
  \end{itemize}
  The factor $\kappa$ is set with {\tt MSBarfact}.
 \item[{\tt bornsuppfuncH=1}:] switches on a Born suppression factor.  
 This factor avoids over-sampling at small transverse momenta, with the result that
 events are spread more evenly over the whole $p_{t,h}$ spectrum, which populates the high-$p_{t,h}$ tail better.
\end{description}

\section{Results}
\label{sec:results}

In the following, we present results for the hadronic $gg \to Zh$ cross section in the SMEFT at NLO QCD, for a center-of-mass energy of $\sqrt{s} = 13.6\ \mathrm{TeV}$.
For all results, we follow Ref.~\cite{CampilloAveleira:2025rbh} and use as input parameters
\begin{align}
G_f = 1.16637 \times 10^{-5}~~\mathrm{GeV}^{-2}, \quad \alpha_s(\mz) = 0.1180,\quad \mt = 172.5~\mathrm{GeV}, \label{eq:num_masses}\\
\mz = 91.1876~\mathrm{GeV},\quad \mw = 80.385~\mathrm{GeV},\quad  \mh=125~\mathrm{GeV},\nonumber    
\end{align}
where the top quark is understood to be on-shell. We neglect the mass of the bottom quark.
We use $\Lambda = 1 $ TeV as the value of the new-physics scale. We use $G_f$ to derive the value of $v$ and do not include SMEFT operators that lead to modifications of $v$, as this would lead purely to an overall rescaling of the cross section. 
For the parton distribution functions, we used the \texttt{PDF4LHC21\_40\_pdfas} set~\cite{Buckley:2014ana,PDF4LHCWorkingGroup:2022cjn}. The central scale is given by half of the invariant mass of the $Zh$ system,
\begin{equation}
\mu_F = \mu_R = \frac{\mzh}{2}\;.
    \label{eq:ZH_SMEFT_num_muf_mur}
\end{equation}
For total cross sections, we use seven-point variations in the range $[1/2,1,2]$; for differential cross sections, we use three-point variations.
\par

To study the sensitivity of the $gg \to Zh$ channel to SMEFT operators, we present results for distributions differential  in $\mzh, \pth$ and $\ptz$ obtained with our implementation. We consider a variation of the Wilson coefficients inspired by the $\mathcal{O}(\Lambda^{-2})$ bounds in Table~3 of Ref.~\cite{terHoeve:2025gey}, obtained without renormalisation-group-equations effects. We present results including linear and quadratic contributions in $1/\Lambda^2$.
In order to discuss the effects of the dimension-six operators, we do not study each of them independently, but instead we consider the different sets of Wilson coefficients in the combinations of Eqs.~\eqref{eq:TriangleModification},\eqref{eq:BoxModification}, and \eqref{eq:LightDoubleTriangleModification}, and for each set we fix all the respective Wilson coefficients simultaneously to non-zero values, such that those combinations are maximised/minimised. This results in the choice of numerical values collected in Table~\ref{tab:ZH_SMEFT_equationCoeffecients}.
We point out that the definition of these benchmark points is based on the sets of operators that modify the different topologies in the $2 \to 2$ amplitude, but in our analysis we always consider the respective contributions to the real emission as well.
We do not study variations of $C_{\varphi G}$, assuming that this Wilson coefficient can be constrained via other measurements. We emphasise that the contribution of $\mathcal{O}_{\varphi G}$ is available in the \POWHEG{} implementation, and is obtained as discussed in Section~\ref{sec:smeft}.
In Figures~\ref{fig:SMEFT_H_pt_Triangle}-\ref{fig:SMEFT_MZH_Box}, we define the $K$-factor as the ratio of the NLO QCD cross section in the SMEFT over the corresponding prediction at LO QCD, that is, we do not always normalise on the LO QCD result in the SM.
\begin{table}[tbp]
    \centering
    \setlength{\tabcolsep}{5pt}
    \setlength{\aboverulesep}{0pt}   
    \setlength{\belowrulesep}{0pt}
    \renewcommand{\arraystretch}{1}
    \begin{tabular}{l Y Y G G Y Y G G}
        \toprule
        & \multicolumn{2}{c}{$C_\Box$}
        & \multicolumn{2}{>{\columncolor{groupgrey}}c}{$C_\triangle$}
        & \multicolumn{2}{c}{$C_{\bowtie,q}$}
        & \multicolumn{2}{>{\columncolor{groupgrey}}c}{$C_{tG}$} \\
        \cmidrule(lr){2-3}\cmidrule(lr){4-5}\cmidrule(lr){6-7}\cmidrule(lr){8-9}
        & \tw{max} & \tw{min} & \tg{max} & \tg{min} & \tw{max} & \tw{min} & \tg{max} & \tg{min} \\
        \midrule
        $C_{t \varphi}$        & -4.412  &  2.839  & \tg{--} & \tg{--} & \tw{--} & \tw{--} & \tg{--} & \tg{--} \\
        $C_{\varphi t}$        &  7.525  & -9.4    & \tg{--} & \tg{--} & \tw{--} & \tw{--} & \tg{--} & \tg{--} \\
        $C_{\varphi Q}^{(1)}$  & -2.8    &  2.9    & \tg{--} & \tg{--} & \tw{--} & \tw{--} & \tg{--} & \tg{--} \\
        $C_{\varphi Q}^{(3)}$  &  0.9    & -1.06   & \tg{--} & \tg{--} & \tw{--} & \tw{--} & \tg{--} & \tg{--} \\
        \midrule
        $C_{\varphi D}$        & -0.853  &  1.492  & \tg{--} & \tg{--} & \tw{--} & \tw{--} & \tg{--} & \tg{--} \\
        $C_{\varphi \Box}$     &  1.865  & -1.724  &  1.865  & -1.724  & \tw{--} & \tw{--} & \tg{--} & \tg{--} \\
        \midrule
        $C_{\varphi u}$        & \tw{--} & \tw{--} & \tg{--} & \tg{--} & -0.315  &  0.546  & \tg{--} & \tg{--} \\
        $C_{\varphi c}$        & \tw{--} & \tw{--} & \tg{--} & \tg{--} & -0.315   &  0.546  & \tg{--} & \tg{--} \\
        $C_{\varphi d}$        & \tw{--} & \tw{--} & \tg{--} & \tg{--} & -1.061  &  0.002  & \tg{--} & \tg{--} \\
        $C_{\varphi s}$        & \tw{--} & \tw{--} & \tg{--} & \tg{--} & -1.061  &  0.002  & \tg{--} & \tg{--} \\
        $C_{\varphi q}^{(1)}$  & \tw{--} & \tw{--} & \tg{--} & \tg{--} &  0.293  & -0.32   & \tg{--} & \tg{--} \\
        \midrule
        $C_{tG}$        & \tw{--} & \tw{--} & \tg{--} & \tg{--} & \tw{--} & \tw{--} &  1      & -1      \\
        \bottomrule
    \end{tabular}
    \caption{Values of the Wilson coefficients chosen to maximise/minimise
             $C_\Box$, $C_\triangle$, $C_{\bowtie,q}$ and $C_{tG}$.
             Dashes denote coefficients set to zero. Variations of $C_{\varphi G}$ are not studied in this paper.}
    \label{tab:ZH_SMEFT_equationCoeffecients}
\end{table}
\par
In Figure~\ref{fig:SMEFT_H_pt_Triangle}, we study the effects of varying the Wilson coefficient, $C_{\varphi \Box}$, modifying the triangle diagrams as in Eq.~\eqref{eq:TriangleModification} on the $\pth$ distribution. Since $C_{\varphi \Box}$ is a rescaling of the Higgs fields, all contributions to the amplitude are rescaled by the same amount and result in an overall rescaling of the squared amplitude at both LO and NLO.
\begin{figure}[tbp]
    \centering
    \includegraphics[width=0.9\linewidth]{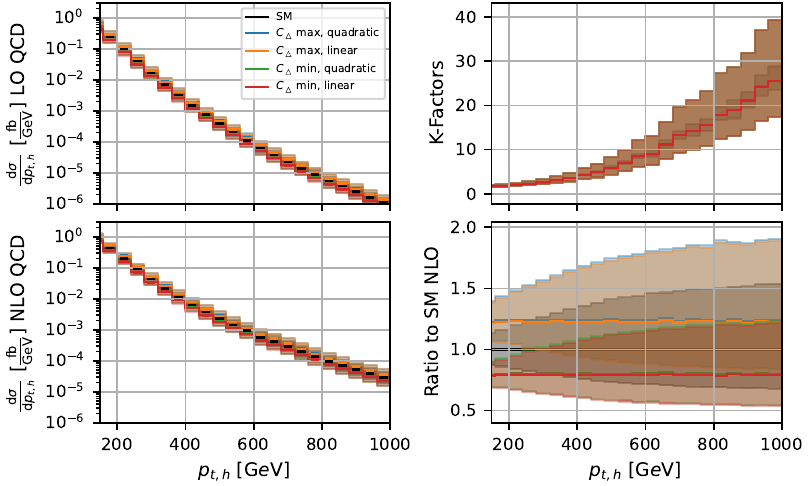}
    \caption{The $\pth$ distribution obtained by maximising and minimising the coefficient modifying the triangle diagrams as given in Eq.~\eqref{eq:TriangleModification}, see Table~\ref{tab:ZH_SMEFT_equationCoeffecients} for the exact values. The scale uncertainties are obtained from the three-point variation around the central scale $\mzh/2$. The deviation is roughly constant at around $20\%$.}
    \label{fig:SMEFT_H_pt_Triangle}
\end{figure}
\par
In Figure~\ref{fig:SMEFT_H_pt_Box}, we study the effects of varying the Wilson coefficients modifying the box diagrams in Eq.~\eqref{eq:BoxModification} on the $\pth$ distribution. From the two left panels, we see that the linear truncation results can lead to unphysical negative distributions both at LO and NLO in QCD in the case of maximal $C_\Box$. This is a consequence of the negative interference between the SMEFT dimension-six operators and the SM, as already observed in Ref.~\cite{Rossia:2023hen}.  When quadratic contributions are included, the effect is still visible as a distortion in the LO distributions for $p_{t,h}$ between $200$ and $400$ GeV. The negative interference is less prominent in the NLO result (cf. the blue lines in the two plots on the left). 
The fact that the dimension-six interference term turns negative indicates that the considered parameter point is not a valid constellation of Wilson coefficients. The chosen combination of Wilson coefficients in Table~\ref{tab:ZH_SMEFT_equationCoeffecients} corresponds to an extremal  scenario, where  each Wilson coefficient takes a value that is maximally allowed by global fits, neglecting correlations. In a more realistic scenario, we expect some Wilson coefficients to be correlated and much closer to their SM values, which leads to a smaller deviation from the SM. Finally, we note that the SMEFT distributions generate more Higgs bosons with high $\pt$, already at LO QCD. The rise of the high-$p_t$ tails in the SMEFT predictions can be understood by noticing that the triangle and box amplitudes in the SM have a destructive interference dictated by unitarity. In the SMEFT, $C_\Box \neq 1$ alters this high-energy behaviour and leads to the enhancements observed in the top left plot of Figure~\ref{fig:SMEFT_H_pt_Box}. As a consequence, the SMEFT $K$-factors in the top right plot are lower compared to the SM. The Standard Model can reach $K$-factors up to $25$ in the high-$\pt$ tail, whereas in SMEFT $K$-factors of around 15 are reached. On the contrary, $C_\triangle \neq 1$ affects the triangle and box contributions in the same way, thus preserving the interference structure of the LO SM amplitude and leading to $K$-factors only different within statistical fluctuations in Figure~\ref{fig:SMEFT_H_pt_Triangle}.
Similarly to the LO QCD case, the deviation of SMEFT distributions from the SM result at NLO QCD is most pronounced in the high-$\pth$ tail, where we can reach a deviation up to a factor of $60$. In Figure~\ref{fig:SMEFT_MZH_Box}, we show the same setup but for the $\mzh$ distribution. Around the $400\,-\,600$ GeV range, the effects of the negative distribution for a maximal $C_\Box$ are seen in the $K$-factors, whereas outside this range all distributions lead to roughly the same $K$-factors. Again, the deviation to the SM is most pronounced in the high-invariant-mass tail, where we can reach a deviation up to a factor of $30$.
\begin{figure}[tbp]
    \centering
    \includegraphics[width=0.9\linewidth]{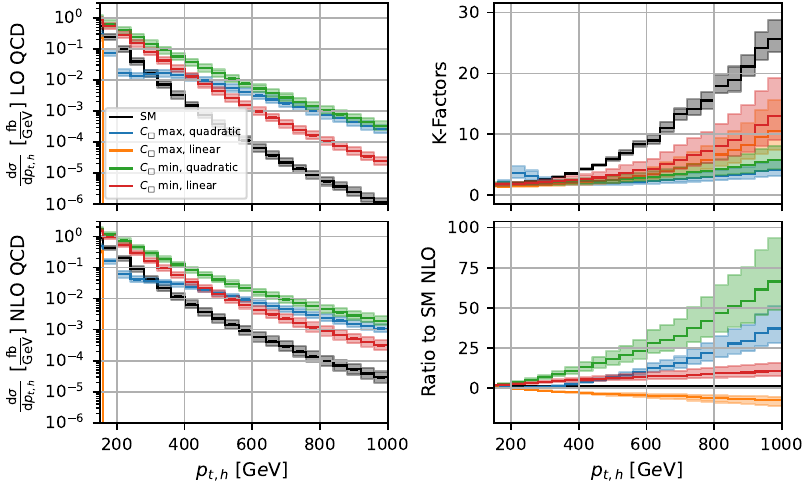}
    \caption{The $\pth$ distribution obtained by maximising and minimising the coefficient modifying the box diagrams as given in Eq.~\eqref{eq:BoxModification}, see Table~\ref{tab:ZH_SMEFT_equationCoeffecients} for the exact values. The scale uncertainties are obtained from the three-point variation around the central scale $\mzh/2$. 
    }
    \label{fig:SMEFT_H_pt_Box}
\end{figure}
\begin{figure}[tbp]
    \centering
    \includegraphics[width=0.9\linewidth]{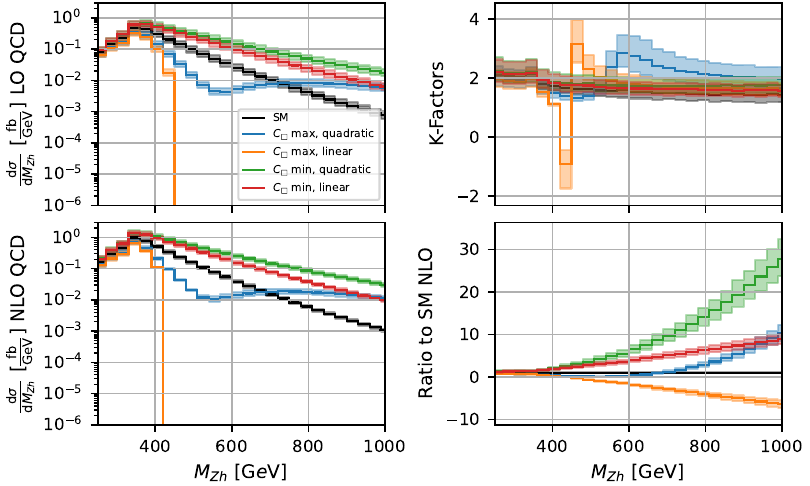}
    \caption{As Figure~\ref{fig:SMEFT_H_pt_Box}, but for the $M_{Zh}$ distribution.}
    \label{fig:SMEFT_MZH_Box}
\end{figure}
\par
In Figure~\ref{fig:SMEFT_Z_pt_LightQuarks}, 
we study the effects of varying the Wilson coefficient modifying the double-triangle diagrams in Eq.~\eqref{eq:LightDoubleTriangleModification} on the $\ptz$ distribution.
We only show the NLO QCD distributions as these operators only contribute to the double-triangle virtual topologies and real corrections. Again, the linearly truncated cross section can become negative, and we notice large deviations from the SM in the high-$\ptz$ tail. The deviation from the SM is much more pronounced in the $\ptz$ distribution than in the $\pth$ distribution, shown in Figure~\ref{fig:SMEFT_H_pt_LightQuarks}. 
One should note that the two distributions have different high-energy profiles also in the SM: the $p_{t,h}$ spectrum is harder than the $p_{t,Z}$ one, which can be explained by the different eikonal factors associated to the radiation of a $Z$ or a Higgs boson from a top-quark line (see Ref.~\cite{Chen:2022rua} for details). The modification induced by $C_{\bowtie,q}$ reduces the above differences in the case of quadratic truncation.
\begin{figure}[tbp]
    \centering
    \includegraphics[width=\linewidth]{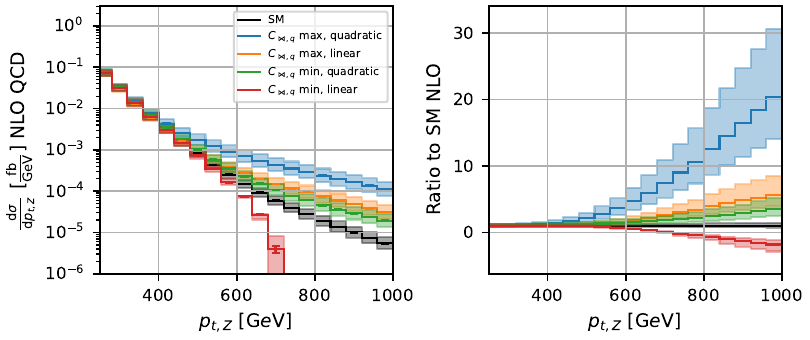}
    \caption{The $\ptz$ distribution obtained by maximising and minimising the coefficient modifying the double-triangle diagrams as given in Eq.~\eqref{eq:LightDoubleTriangleModification}, see Table~\ref{tab:ZH_SMEFT_equationCoeffecients} for the exact values. The scale uncertainties are obtained from the three-point variation around the central scale $\mzh/2$.}
    \label{fig:SMEFT_Z_pt_LightQuarks}
\end{figure}
\begin{figure}[tbp]
    \centering
    \includegraphics[width=\linewidth]{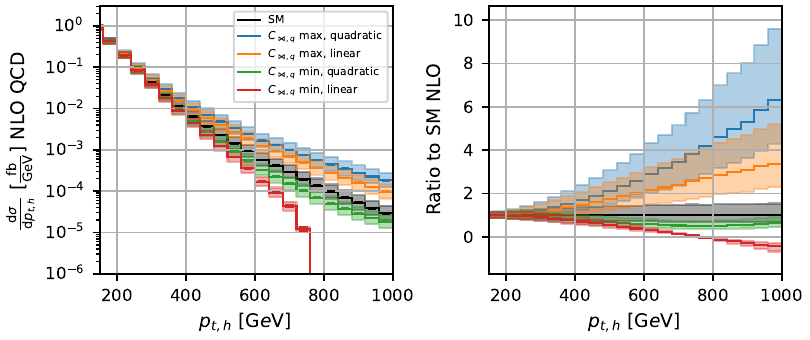}
    \caption{Same as Figure~\ref{fig:SMEFT_Z_pt_LightQuarks} but for $\pth$.}
    \label{fig:SMEFT_H_pt_LightQuarks}
\end{figure}
\par
In Figures~\ref{fig:SMEFT_Z_pt_Chromo} and \ref{fig:SMEFT_M_ZH_Chromo}, 
we study the effects of varying the chromomagnetic operator on the $\ptz$ and the $\mzh$ distributions. We recall that, according to the loop counting defined in Section~\ref{sec:smeft}, an insertion of $\mathcal{O}_{tG}$ already counts as an additional loop.
Therefore, we consider insertions of $\mathcal{O}_{tG}$ into the one-loop $2 \rightarrow 2$ diagrams but not in the two-loop $2 \rightarrow 2$ or 1-loop $2 \rightarrow 3$ diagrams, which would count as higher-order contributions.
We show only the NLO QCD and furthermore only one truncation, as the chromomagnetic operators only affect the virtual corrections and the two truncation orders therefore agree with each other.
We see that the deviation in the high-$\ptz$ tail is much less pronounced than in the high-$\mzh$ tail. Since the $\ptz$ spectrum gets a large contribution from the real corrections, to which the chromomagnetic operator does not contribute, such a behaviour is expected. We furthermore observed smaller deviations from the SM in the $\pth$ distribution than in the case of $\ptz$, although we do not show it here. This can be explained by the fact that the contribution from real emission in the $\pth$ tails in the SM is even more prominent than for $\ptz$ \cite{Hespel:2015zea,Chen:2022rua}.
\begin{figure}[tbp]
    \centering
    \includegraphics[width=\linewidth]{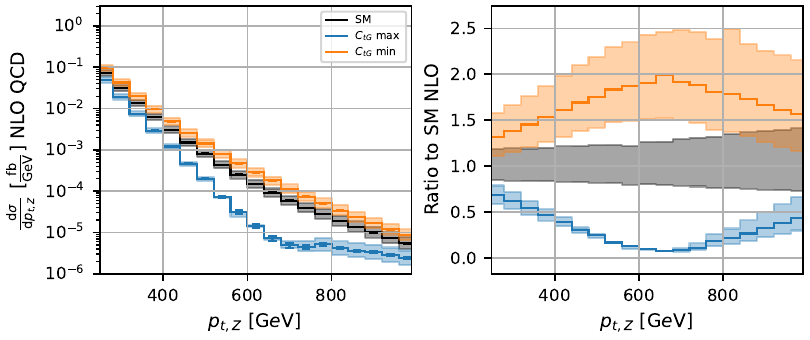}
    \caption{The $\ptz$ distribution obtained by maximising and minimising the coefficient modifying the chromomagnetic operator, see Table~\ref{tab:ZH_SMEFT_equationCoeffecients} for the exact values. The scale uncertainties are obtained from the three-point variation around the central scale $\mzh/2$.}
    \label{fig:SMEFT_Z_pt_Chromo}
\end{figure}

\begin{figure}[tbp]
    \centering
    \includegraphics[width=\linewidth]{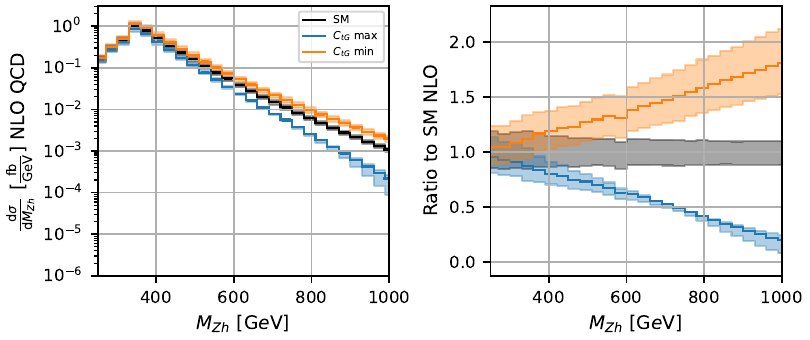}
    \caption{The $\mzh$ distribution obtained by maximising and minimising the coefficient modifying the chromomagnetic operator, see Table~\ref{tab:ZH_SMEFT_equationCoeffecients} for the exact values. The scale uncertainties are obtained from the three-point variation around the central scale $\mzh/2$.}
    \label{fig:SMEFT_M_ZH_Chromo}
\end{figure}
\par
In Table~\ref{table:SMEFT_LO_NLO_xsec}, we present results for the inclusive cross section and we compare the impact of the scale and top-mass-scheme uncertainties on different predictions. The scale uncertainties are obtained by a seven-point scale variation around the central value, and we observe that they do not show significant differences compared to the SM result.
The top-mass scheme uncertainties are obtained as the envelope of the predictions in which the top mass is evaluated in the $\overline{\mathrm{MS}}$ scheme at scales $\mu_t=\{\mzh,\mzh/2,\mzh/4\}$.  The predictions in Table~\ref{table:SMEFT_LO_NLO_xsec} for the selected values of $C_\Box$ can have a top-mass-scheme uncertainty that differs from the SM result. In particular, the minimal $C_\Box$ leads to cross sections with a reduced uncertainty, both at LO and NLO. 
We recall that a change in the top-mass renormalisation scheme affects the position and the shape of the peak of the invariant mass distribution, and leads to large relative differences in the high-energy tails. In the case of a non-zero $C_\Box$, these effects combine with the alteration of the interference between triangle and box amplitudes discussed above. 
Together these effects make the top-mass scheme uncertainties sensitive to the values of the Wilson coefficients. In Figure \ref{fig:SMEFT_M_ZH_Chromo_normalised}, we show the $\mzh$ distribution normalised to the peaks. For our choice of minimal $C_\Box$, the peak region is broader compared to the SM. This can explain the reduced top mass renormalisation scheme uncertainties in Table~\ref{table:SMEFT_LO_NLO_xsec} with respect to the SM one.

\begin{figure}[tbp]
    \centering
    \includegraphics[width=\linewidth]{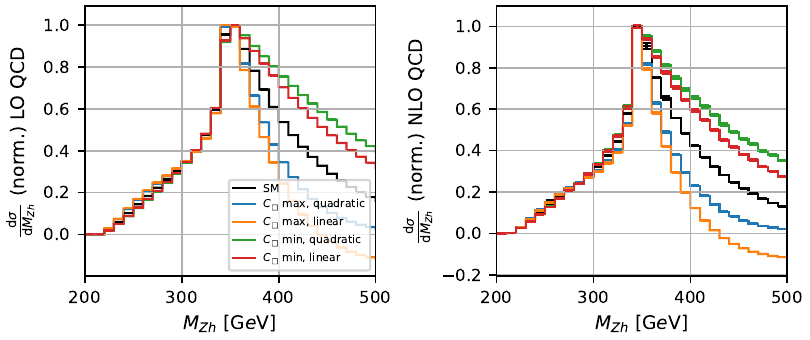}
    \caption{The $\mzh$ distribution obtained by maximising and minimising the coefficient modifying the box diagrams as given in Eq.~\eqref{eq:BoxModification}, see Table~\ref{tab:ZH_SMEFT_equationCoeffecients} for the exact values. We show the different distributions normalised to their respective peak.}
    \label{fig:SMEFT_M_ZH_Chromo_normalised}
\end{figure}
\begin{table}[htbp]
    \centering
    \renewcommand{\arraystretch}{1.5}
    \begin{tabular}{l l c c >{\columncolor{groupgrey}}c >{\columncolor{groupgrey}}c}
    \toprule
     & & \multicolumn{2}{c}{max}
       & \multicolumn{2}{>{\columncolor{groupgrey}}c}{min} \\
    \cmidrule(lr){3-4} \cmidrule(lr){5-6}
    $\sigma$ [fb] & QCD & quadratic & linear & quadratic & linear \\
    \midrule
    \multirow{2}{*}{SM}
      & LO  & \multicolumn{4}{c}{$70.61^{+26+0\%}_{-20-24\%}$} \\
      & NLO & \multicolumn{4}{c}{$130.5^{+16+0\%}_{-14-13\%}$} \\
    \midrule
    \multirow{2}{*}{Triangle ($C_\triangle$)}
      & LO  & $87.5^{+26+0\%}_{-20-24\%}$ & $86.6^{+26+0\%}_{-20-24\%}$
            & $56.6^{+26+0\%}_{-20-24\%}$ & $55.8^{+26+0\%}_{-20-24\%}$ \\
      & NLO & $161^{+17+0\%}_{-14-13\%}$  & $160^{+16+0\%}_{-14-13\%}$
            & $104^{+17+0\%}_{-14-13\%}$  & $103^{+17+0\%}_{-14-13\%}$ \\
    \cmidrule(l){1-6}
    \multirow{2}{*}{Box ($C_\Box$)}
      & LO  & $42.4^{+26+0\%}_{-20-24\%}$ & $17.5^{+24+0\%}_{-18-78\%}$
            & $157^{+27+0\%}_{-20-12\%}$  & $129^{+27+0\%}_{-20-17\%}$ \\
      & NLO & $79.5^{+16+0\%}_{-15-13\%}$ & $27.7^{+12+0\%}_{-11-54\%}$
            & $300^{+17+0\%}_{-15-5\%}$   & $242^{+17+0\%}_{-14-9\%}$ \\
    \cmidrule(l){1-6}
    Light quarks ($C_{\bowtie,q}$)
      & NLO & $135^{+17+0\%}_{-14-13\%}$  & $133^{+16+0\%}_{-15-14\%}$
            & $130^{+16+0\%}_{-14-14\%}$  & $129^{+16+0\%}_{-14-14\%}$ \\
    \cmidrule(l){1-6}
    Chromomagnetic ($C_{tG}$)
      & NLO & \multicolumn{2}{c}{$108^{+15+0\%}_{-13-10\%}$}
            & \multicolumn{2}{>{\columncolor{groupgrey}}c}{$153^{+17+0\%}_{-14-16\%}$} \\
    \bottomrule
    \end{tabular}
    \caption{Inclusive cross section for $gg \to Zh$ at LO and NLO QCD in the SM and for the
    SMEFT benchmark points in which the Wilson coefficients are chosen to
    maximise or minimise the coefficients in
    Table \ref{tab:ZH_SMEFT_equationCoeffecients}. 
    For $C_{tG}$ the linear and quadratic truncations coincide, so a single
    value is given.
    The format of the results is
    $\sigma~\pm~\Delta_\text{scale}[\%]~\pm~\Delta_{\mt}[\%]$. }
    \label{table:SMEFT_LO_NLO_xsec}
\end{table}

\section{Conclusions}
\label{sec:concl}
We have presented the NLO QCD corrections for the loop-induced process $gg\to Zh$ in the SMEFT, restricting ourselves to the leading CP-conserving ope\-rators at dimension six. 
We have implemented our results into the public \POWHEG{} framework, combining analytic two-loop virtual corrections with real-emission amplitudes generated with \texttt{GoSam}. The implementation allows the Wilson coefficients to be varied by the user and retains the dependence on the input parameters analytically, allowing for instance to vary the renormalisation scheme for the top-quark mass. 
The chromomagnetic operator is loop-induced for weakly interacting, renormalisable UV completions, therefore we have included it at linear dimension-six level as an insertion into one-loop diagrams.
The inclusion of such operators required a careful treatment of the $\gamma_5$ dependence, which we computed in both the Kreimer scheme, with the reading point at the SMEFT vertex, and a BMHV scheme. After the introduction of a finite counterterm in the BMHV scheme to restore the Slavnov--Taylor identities, the two calculations agree.
\\
For the numerical analysis of our results we have chosen scenarios in which we varied Wilson coefficients in front of triangle, box and double-triangle diagrams, including real corrections, as well as the chromomagnetic operator. We have explored different EFT truncation options in the cross section: keeping only linear dimension-six terms in the cross section or allowing for quadratic terms in the EFT truncation while keeping the matrix elements at LO in the EFT expansion. The two possibilities show sizeable differences in their predictions, but one needs to account for the fact that we maximised the coefficients independently within the current bounds. The linearly truncated option leads to negative cross sections in some cases, questioning the EFT validity for the considered parameter point. 

Our results show that the cross sections at LO and NLO QCD have a strong dependence on the Wilson coefficients and cannot be described by a flat $K$-factor. The $K$-factors and the ratio of the SMEFT cross section to the SM one show also an important dependence on the kinematic variables. In particular, as already noted for the SM differential cross sections, the $K$-factors can be rather large for large values of $p_{t,h}$. The renormalisation scheme uncertainty for the top quark mass depends sizeably on the chosen Wilson coefficients.

The strong sensitivity of the boosted region confirms the potential of gluon-induced $Zh$ production as a probe of anomalous Higgs, top-quark and electroweak interactions, but needs to be carefully interpreted in terms of validity of the EFT expansion. At the same time, the large and operator-dependent QCD corrections and their dependence on the kinematic variables highlight the importance of using NLO-accurate SMEFT predictions rather than LO results corrected with flat $K$-factors. The implementation presented here provides the necessary tool for detailed phenomenological studies of $gg\to Zh$ in the SMEFT at NLO QCD. 
Directions to pursue in future work are the inclusion of running for Wilson coefficients and the combination with quark initiated $Zh$ production in SMEFT.

\section*{Acknowledgements}
This research was supported by the Deutsche Forschungsgemeinschaft (DFG, German Research Foundation) under grant 396021762 - TRR 257. The work of RG is supported by a STARS@UniPD grant under the acronym “HiggsPairs” and in part by the Italian MUR Departments of Excellence grant 2023-2027 ``Quantum Frontiers”. 
SJ is supported by a Royal Society University Research
Fellowship (URF/R1/201268, URF/R/251034) and by the UK Science and Technology Facilities Council under contracts ST/X000745/1 and ST/X003167/1.
The authors acknowledge support from the COMETA COST Action CA22130.

\appendix
\section{Restoration of Slavnov-Taylor identities}
\label{app:STrestoration}
The Slavnov-Taylor (ST) identities relevant for this paper connect amputated matrix elements with an external $Z$ boson with momentum $p_Z^\mu$ to amputated matrix elements with an external neutral Goldstone boson, $G_0$. In momentum space, the identities can be written as
\begin{equation}\label{eq:st_zg0}
   i p_{Z, \mu} \mathcal{M}(Z^\mu(p_Z), \phi_i(q_i)) - m_Z \mathcal{M}(G_0(p_Z), \phi_i(q_i)) = 0,
\end{equation}
where $\phi_i(q_i)$ are arbitrary external fields with momentum $q_i$ and $m_Z$ is the mass of the $Z$ boson.
When the BMHV scheme is employed in the calculation of the contribution of $\mathcal{O}_{tG}$ to the $gg\rightarrow Z h$ amplitude, we observe that the ST identity is violated by a term that depends on the gauge parameter for the $Z$ boson, $\xi_Z$, 
\begin{equation}\label{eq:BMHV_STI_violation}
\begin{split}
    i p_{Z, \rho} &\mathcal{M}^{\mu \nu \rho}(g^{\mu,a}(p_1), g^{\nu,b}(p_2), Z^\rho(p_Z), h) - m_Z \mathcal{M}^{\mu \nu}(g^{\mu,a}(p_1), g^{\nu,b}(p_2),G_0, h) = \\
    &= -\frac{i 2^{3/4}  C_{tG} \sqrt{\alpha_s} \sqrt{G_f} m_t m_Z \delta
   ^{ab} \left(2 s- m_Z^2 \xi _Z\right)
   {\epsilon }^{\mu \nu\rho\sigma}p_1^\rho p_2^\sigma}{\pi ^{3/2} \left(s-m_Z^2 \xi _Z\right)\Lambda^2},
\end{split}
\end{equation}
where the initial gluons have momenta $p_1, p_2$ and color indices $a,b$ respectively, $G_f$ is the Fermi constant and $s=(p_1+p_2)^2$.
The validity of the ST identities can be restored by adding the following counterterm operators, defined in the broken phase, to the Lagrangian,
\begin{equation}\label{eq:BMHV_counterterms}
\begin{split}
\mathcal{L}_{ct} &\supset \frac{C_{tG}}{\Lambda^2}  (\mathcal{O}_{ct_1} + \mathcal{O}_{ct_2}), \\ 
    \mathcal{O}_{ct_1} = \frac{\sqrt{2}g_s m_t}{8\pi^2}~G_{\mu\nu}^a&\tilde G_{\mu\nu}^aG_0,\quad\mathcal{O}_{ct_2} = \frac{\sqrt{2}g_s m_t}{8\pi^2v}~G_{\mu\nu}^a\tilde G_{\mu\nu}^a G_0 h, 
\end{split}
\end{equation}
with $\tilde{G}^{\mu\nu}=\tfrac{1}{2}\epsilon^{\mu\nu\rho\sigma}G_{\rho\sigma}$.
The new operators are included in the \texttt{UFO} model file for the generation of the Feynman rules with \texttt{SmeftFR}. This results in the generation of new tree-level diagrams, like the ones in Figure~\ref{fig:OtG_ct_diags}, that cancel the spurious term in Eq.~\eqref{eq:BMHV_STI_violation} exactly.

\begin{figure}[t]
    \centering
    \begin{subfigure}{0.31\textwidth}
    \centering
        \includegraphics[width=0.9\textwidth]{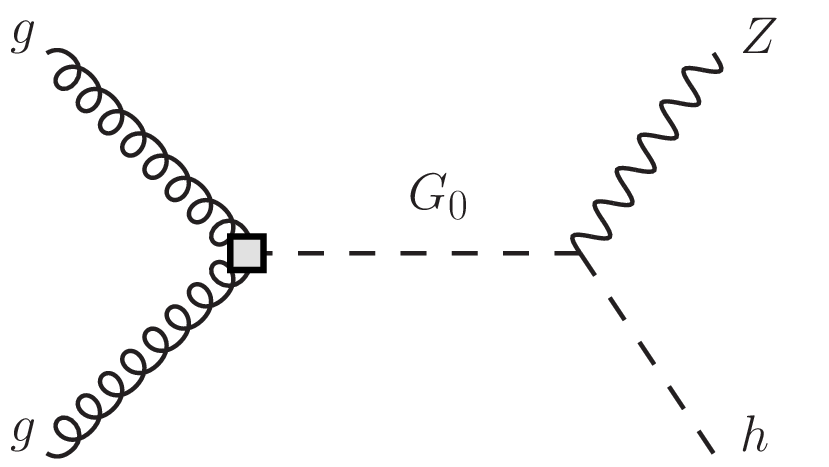}
        \caption{}
        \label{fig:tri}
    \end{subfigure}
    \begin{subfigure}{0.31\textwidth}
    \centering
        \includegraphics[width=0.9\textwidth]{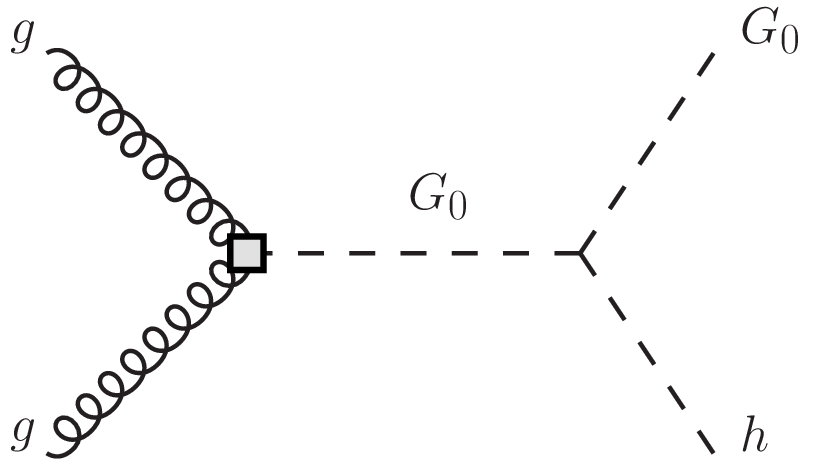}
        \caption{}
        \label{fig:box}
    
    \end{subfigure}
    \begin{subfigure}{0.31\textwidth}
    \centering
        \includegraphics[width=0.60\textwidth]{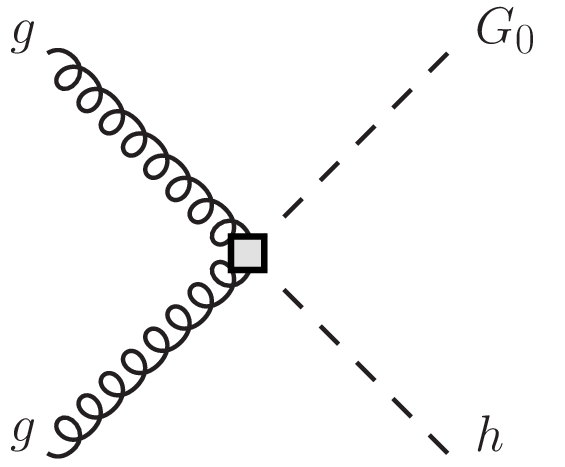}
        \caption{}
        \label{fig:tri}
    \end{subfigure}
    \caption{Feynman diagrams with the insertion of the counterterm operators of Eq.~\eqref{eq:BMHV_counterterms} in the BMHV scheme. The counterterm insertions are shown as grey boxes. Only diagram (a) is required for the $gg \to Zh$ amplitude, whereas (b) and (c) are also needed to verify the ST identity in Eq.~\eqref{eq:st_zg0}}
    \label{fig:OtG_ct_diags}
\end{figure}

\bibliographystyle{utphys} 
\bibliography{ggHZ_SMEFT}

\providecommand{\href}[2]{#2}\begingroup\raggedright\begin{thebibliography}{10}

\bibitem{ATLAS:2023jdk}
{\bfseries ATLAS} Collaboration, G.~Aad {\em et~al.}, ``{Study of High-Transverse-Momentum Higgs Boson Production in Association with a Vector Boson in the qqbb Final State with the ATLAS Detector},'' \href{http://dx.doi.org/10.1103/PhysRevLett.132.131802}{{\em Phys. Rev. Lett.} {\bfseries 132} no.~13, (2024) 131802}, \href{http://arxiv.org/abs/2312.07605}{{\ttfamily arXiv:2312.07605 [hep-ex]}}.

\bibitem{CMS:2026fsx}
{\bfseries CMS} Collaboration, A.~Hayrapetyan {\em et~al.}, ``{Search for a boosted Higgs boson decaying to bottom quark pairs in association with a W or Z boson in proton-proton collisions at s=13TeV},'' \href{http://dx.doi.org/10.1016/j.physletb.2026.140534}{{\em Phys. Lett. B} {\bfseries 879} (2026) 140534}, \href{http://arxiv.org/abs/2601.05362}{{\ttfamily arXiv:2601.05362 [hep-ex]}}.

\bibitem{ATLAS:2024yzu}
{\bfseries ATLAS} Collaboration, G.~Aad {\em et~al.}, ``{Measurements of WH and ZH production with Higgs boson decays into bottom quarks and direct constraints on the charm Yukawa coupling in 13 TeV pp collisions with the ATLAS detector},'' \href{http://dx.doi.org/10.1007/JHEP04(2025)075}{{\em JHEP} {\bfseries 04} (2025) 075}, \href{http://arxiv.org/abs/2410.19611}{{\ttfamily arXiv:2410.19611 [hep-ex]}}.

\bibitem{CMS:2019hve}
{\bfseries CMS} Collaboration, A.~M. Sirunyan {\em et~al.}, ``{A search for the standard model Higgs boson decaying to charm quarks},'' \href{http://dx.doi.org/10.1007/JHEP03(2020)131}{{\em JHEP} {\bfseries 03} (2020) 131}, \href{http://arxiv.org/abs/1912.01662}{{\ttfamily arXiv:1912.01662 [hep-ex]}}.

\bibitem{Dicus:1988yh}
D.~A. Dicus and C.~Kao, ``{Higgs Boson - $Z^0$ Production From Gluon Fusion},'' \href{http://dx.doi.org/10.1103/PhysRevD.38.1008}{{\em Phys. Rev. D} {\bfseries 38} (1988) 1008}. [Erratum: Phys.Rev.D 42, 2412 (1990)].

\bibitem{Kniehl:1990iva}
B.~A. Kniehl, ``{Associated Production of Higgs and Z Bosons From Gluon Fusion in Hadron Collisions},'' \href{http://dx.doi.org/10.1103/PhysRevD.42.2253}{{\em Phys. Rev. D} {\bfseries 42} (1990) 2253--2258}.

\bibitem{Englert:2013vua}
C.~Englert, M.~McCullough, and M.~Spannowsky, ``{Gluon-initiated associated production boosts Higgs physics},'' \href{http://dx.doi.org/10.1103/PhysRevD.89.013013}{{\em Phys. Rev. D} {\bfseries 89} no.~1, (2014) 013013}, \href{http://arxiv.org/abs/1310.4828}{{\ttfamily arXiv:1310.4828 [hep-ph]}}.

\bibitem{Becker:2020rjp}
K.~Becker {\em et~al.}, ``{Precise predictions for boosted Higgs production},'' \href{http://dx.doi.org/10.21468/SciPostPhysCore.7.1.001}{{\em SciPost Phys. Core} {\bfseries 7} (2024) 001}, \href{http://arxiv.org/abs/2005.07762}{{\ttfamily arXiv:2005.07762 [hep-ph]}}.

\bibitem{Baglio:2022wzu}
J.~Baglio, C.~Duhr, B.~Mistlberger, and R.~Szafron, ``{Inclusive production cross sections at N$^{3}$LO},'' \href{http://dx.doi.org/10.1007/JHEP12(2022)066}{{\em JHEP} {\bfseries 12} (2022) 066}, \href{http://arxiv.org/abs/2209.06138}{{\ttfamily arXiv:2209.06138 [hep-ph]}}.

\bibitem{Ferrera:2014lca}
G.~Ferrera, M.~Grazzini, and F.~Tramontano, ``{Associated ZH production at hadron colliders: the fully differential NNLO QCD calculation},'' \href{http://dx.doi.org/10.1016/j.physletb.2014.11.040}{{\em Phys. Lett. B} {\bfseries 740} (2015) 51--55}, \href{http://arxiv.org/abs/1407.4747}{{\ttfamily arXiv:1407.4747 [hep-ph]}}.

\bibitem{Campbell:2016jau}
J.~M. Campbell, R.~K. Ellis, and C.~Williams, ``{Associated production of a Higgs boson at NNLO},'' \href{http://dx.doi.org/10.1007/JHEP06(2016)179}{{\em JHEP} {\bfseries 06} (2016) 179}, \href{http://arxiv.org/abs/1601.00658}{{\ttfamily arXiv:1601.00658 [hep-ph]}}.

\bibitem{Han:1991ia}
T.~Han and S.~Willenbrock, ``{QCD correction to the $p p \to W H$ and $Z H$ total cross-sections},'' \href{http://dx.doi.org/10.1016/0370-2693(91)90572-8}{{\em Phys. Lett. B} {\bfseries 273} (1991) 167--172}.

\bibitem{Brein:2003wg}
O.~Brein, A.~Djouadi, and R.~Harlander, ``{NNLO QCD corrections to the Higgs-strahlung processes at hadron colliders},'' \href{http://dx.doi.org/10.1016/j.physletb.2003.10.112}{{\em Phys. Lett. B} {\bfseries 579} (2004) 149--156}, \href{http://arxiv.org/abs/hep-ph/0307206}{{\ttfamily arXiv:hep-ph/0307206}}.

\bibitem{Brein:2012ne}
O.~Brein, R.~V. Harlander, and T.~J.~E. Zirke, ``{vh@nnlo - Higgs Strahlung at hadron colliders},'' \href{http://dx.doi.org/10.1016/j.cpc.2012.11.002}{{\em Comput. Phys. Commun.} {\bfseries 184} (2013) 998--1003}, \href{http://arxiv.org/abs/1210.5347}{{\ttfamily arXiv:1210.5347 [hep-ph]}}.

\bibitem{Harlander:2018yio}
R.~V. Harlander, J.~Klappert, S.~Liebler, and L.~Simon, ``{vh@nnlo-v2: New physics in Higgs Strahlung},'' \href{http://dx.doi.org/10.1007/JHEP05(2018)089}{{\em JHEP} {\bfseries 05} (2018) 089}, \href{http://arxiv.org/abs/1802.04817}{{\ttfamily arXiv:1802.04817 [hep-ph]}}.

\bibitem{Ciccolini:2003jy}
M.~L. Ciccolini, S.~Dittmaier, and M.~Kramer, ``{Electroweak radiative corrections to associated WH and ZH production at hadron colliders},'' \href{http://dx.doi.org/10.1103/PhysRevD.68.073003}{{\em Phys. Rev. D} {\bfseries 68} (2003) 073003}, \href{http://arxiv.org/abs/hep-ph/0306234}{{\ttfamily arXiv:hep-ph/0306234}}.

\bibitem{Denner:2011id}
A.~Denner, S.~Dittmaier, S.~Kallweit, and A.~Muck, ``{Electroweak corrections to Higgs-strahlung off W/Z bosons at the Tevatron and the LHC with HAWK},'' \href{http://dx.doi.org/10.1007/JHEP03(2012)075}{{\em JHEP} {\bfseries 03} (2012) 075}, \href{http://arxiv.org/abs/1112.5142}{{\ttfamily arXiv:1112.5142 [hep-ph]}}.

\bibitem{Denner:2014cla}
A.~Denner, S.~Dittmaier, S.~Kallweit, and A.~M{\"u}ck, ``{HAWK 2.0: A Monte Carlo program for Higgs production in vector-boson fusion and Higgs strahlung at hadron colliders},'' \href{http://dx.doi.org/10.1016/j.cpc.2015.04.021}{{\em Comput. Phys. Commun.} {\bfseries 195} (2015) 161--171}, \href{http://arxiv.org/abs/1412.5390}{{\ttfamily arXiv:1412.5390 [hep-ph]}}.

\bibitem{Cepeda:2019klc}
M.~Cepeda {\em et~al.}, ``{Report from Working Group 2}: {Higgs Physics at the HL-LHC and HE-LHC},'' \href{http://dx.doi.org/10.23731/CYRM-2019-007.221}{{\em CERN Yellow Rep. Monogr.} {\bfseries 7} (2019) 221--584}, \href{http://arxiv.org/abs/1902.00134}{{\ttfamily arXiv:1902.00134 [hep-ph]}}.

\bibitem{Altenkamp:2012sx}
L.~Altenkamp, S.~Dittmaier, R.~V. Harlander, H.~Rzehak, and T.~J.~E. Zirke, ``{Gluon-induced Higgs-strahlung at next-to-leading order QCD},'' \href{http://dx.doi.org/10.1007/JHEP02(2013)078}{{\em JHEP} {\bfseries 02} (2013) 078}, \href{http://arxiv.org/abs/1211.5015}{{\ttfamily arXiv:1211.5015 [hep-ph]}}.

\bibitem{Hasselhuhn:2016rqt}
A.~Hasselhuhn, T.~Luthe, and M.~Steinhauser, ``{On top quark mass effects to $gg\to ZH$ at NLO},'' \href{http://dx.doi.org/10.1007/JHEP01(2017)073}{{\em JHEP} {\bfseries 01} (2017) 073}, \href{http://arxiv.org/abs/1611.05881}{{\ttfamily arXiv:1611.05881 [hep-ph]}}.

\bibitem{Davies:2020drs}
J.~Davies, G.~Mishima, and M.~Steinhauser, ``{Virtual corrections to $gg\to ZH$ in the high-energy and large-$m_t$ limits},'' \href{http://dx.doi.org/10.1007/JHEP03(2021)034}{{\em JHEP} {\bfseries 03} (2021) 034}, \href{http://arxiv.org/abs/2011.12314}{{\ttfamily arXiv:2011.12314 [hep-ph]}}.

\bibitem{Davies:2025out}
J.~Davies, D.~Grau, K.~Sch{\"o}nwald, M.~Steinhauser, D.~Stremmer, and M.~Vitti, ``{Two-loop QCD corrections to ZH and off-shell Z boson pair production in gluon fusion},'' \href{http://dx.doi.org/10.1007/JHEP03(2026)200}{{\em JHEP} {\bfseries 03} (2026) 200}, \href{http://arxiv.org/abs/2509.07072}{{\ttfamily arXiv:2509.07072 [hep-ph]}}.

\bibitem{Bonciani:2018omm}
R.~Bonciani, G.~Degrassi, P.~P. Giardino, and R.~Gr{\"o}ber, ``{Analytical Method for Next-to-Leading-Order QCD Corrections to Double-Higgs Production},'' \href{http://dx.doi.org/10.1103/PhysRevLett.121.162003}{{\em Phys. Rev. Lett.} {\bfseries 121} no.~16, (2018) 162003}, \href{http://arxiv.org/abs/1806.11564}{{\ttfamily arXiv:1806.11564 [hep-ph]}}.

\bibitem{Alasfar:2021ppe}
L.~Alasfar, G.~Degrassi, P.~P. Giardino, R.~Gr{\"o}ber, and M.~Vitti, ``{Virtual corrections to $gg\to ZH$ via a transverse momentum expansion},'' \href{http://dx.doi.org/10.1007/JHEP05(2021)168}{{\em JHEP} {\bfseries 05} (2021) 168}, \href{http://arxiv.org/abs/2103.06225}{{\ttfamily arXiv:2103.06225 [hep-ph]}}.

\bibitem{Bellafronte:2022jmo}
L.~Bellafronte, G.~Degrassi, P.~P. Giardino, R.~Gr{\"o}ber, and M.~Vitti, ``{Gluon fusion production at NLO: merging the transverse momentum and the high-energy expansions},'' \href{http://dx.doi.org/10.1007/JHEP07(2022)069}{{\em JHEP} {\bfseries 07} (2022) 069}, \href{http://arxiv.org/abs/2202.12157}{{\ttfamily arXiv:2202.12157 [hep-ph]}}.

\bibitem{Degrassi:2022mro}
G.~Degrassi, R.~Gr{\"o}ber, M.~Vitti, and X.~Zhao, ``{On the NLO QCD corrections to gluon-initiated ZH production},'' \href{http://dx.doi.org/10.1007/JHEP08(2022)009}{{\em JHEP} {\bfseries 08} (2022) 009}, \href{http://arxiv.org/abs/2205.02769}{{\ttfamily arXiv:2205.02769 [hep-ph]}}.

\bibitem{Wang:2021rxu}
G.~Wang, X.~Xu, Y.~Xu, and L.~L. Yang, ``{Next-to-leading order corrections for $gg\to ZH$ with top quark mass dependence},'' \href{http://dx.doi.org/10.1016/j.physletb.2022.137087}{{\em Phys. Lett. B} {\bfseries 829} (2022) 137087}, \href{http://arxiv.org/abs/2107.08206}{{\ttfamily arXiv:2107.08206 [hep-ph]}}.

\bibitem{Das:2025qym}
G.~Das, C.~Dey, M.~C. Kumar, and K.~Samanta, ``{Threshold improved $Z H$ production at the LHC},'' \href{http://arxiv.org/abs/2508.20676}{{\ttfamily arXiv:2508.20676 [hep-ph]}}.

\bibitem{Das:2025wbj}
G.~Das, C.~Dey, M.~C. Kumar, and K.~Samanta, ``{Soft gluon resummation for gluon fusion ZH production},'' \href{http://dx.doi.org/10.1103/mxxw-bvm3}{{\em Phys. Rev. D} {\bfseries 113} no.~1, (2026) 014024}, \href{http://arxiv.org/abs/2501.10330}{{\ttfamily arXiv:2501.10330 [hep-ph]}}.

\bibitem{Chen:2020gae}
L.~Chen, G.~Heinrich, S.~P. Jones, M.~Kerner, J.~Klappert, and J.~Schlenk, ``{$ZH$ production in gluon fusion: two-loop amplitudes with full top quark mass dependence},'' \href{http://dx.doi.org/10.1007/JHEP03(2021)125}{{\em JHEP} {\bfseries 03} (2021) 125}, \href{http://arxiv.org/abs/2011.12325}{{\ttfamily arXiv:2011.12325 [hep-ph]}}.

\bibitem{Chen:2022rua}
L.~Chen, J.~Davies, G.~Heinrich, S.~P. Jones, M.~Kerner, G.~Mishima, J.~Schlenk, and M.~Steinhauser, ``{ZH production in gluon fusion at NLO in QCD},'' \href{http://dx.doi.org/10.1007/JHEP08(2022)056}{{\em JHEP} {\bfseries 08} (2022) 056}, \href{http://arxiv.org/abs/2204.05225}{{\ttfamily arXiv:2204.05225 [hep-ph]}}.

\bibitem{CampilloAveleira:2025rbh}
B.~Campillo~Aveleira {\em et~al.}, ``{$gg \to ZH$: Updated predictions at NLO QCD},'' \href{http://dx.doi.org/10.21468/SciPostPhysCommRep.16}{{\em SciPost Phys. Comm. Rep.} (2026) }, \href{http://arxiv.org/abs/2508.09905}{{\ttfamily arXiv:2508.09905 [hep-ph]}}.

\bibitem{Davies:2025qjr}
J.~Davies, K.~Sch{\"o}nwald, M.~Steinhauser, and D.~Stremmer, ``{ggxy: A flexible library to compute gluon-induced cross sections},'' \href{http://dx.doi.org/10.1016/j.cpc.2025.109933}{{\em Comput. Phys. Commun.} {\bfseries 320} (2026) 109933}, \href{http://arxiv.org/abs/2506.04323}{{\ttfamily arXiv:2506.04323 [hep-ph]}}.

\bibitem{Davies:2026uxl}
J.~Davies, K.~Sch{\"o}nwald, M.~Steinhauser, and D.~Stremmer, ``{gg {\textrightarrow} ZH at NLO matched to parton showers with ggxy and POWHEG},'' \href{http://dx.doi.org/10.1007/JHEP07(2026)146}{{\em JHEP} {\bfseries 07} (2026) 146}, \href{http://arxiv.org/abs/2603.15762}{{\ttfamily arXiv:2603.15762 [hep-ph]}}.

\bibitem{Zhang:2026nse}
L.~Zhang and C.~Palmer, ``{Loop-induced $gg\to ZH$ at NLO+PS for LHC simulations: exact, fast scale and PDF event weights, theory uncertainties, and the limits of rescaled LO+PS},'' \href{http://arxiv.org/abs/2611.23020}{{\ttfamily arXiv:2611.23020 [hep-ph]}}.

\bibitem{Davies:2025otz}
J.~Davies, D.~Grau, K.~Sch{\"o}nwald, M.~Steinhauser, and D.~Stremmer, ``{Three-loop corrections to gg {\textrightarrow} ZH in the large top quark mass limit},'' \href{http://dx.doi.org/10.1007/JHEP02(2026)191}{{\em JHEP} {\bfseries 02} (2026) 191}, \href{http://arxiv.org/abs/2512.00156}{{\ttfamily arXiv:2512.00156 [hep-ph]}}.

\bibitem{Englert:2016hvy}
C.~Englert, R.~Rosenfeld, M.~Spannowsky, and A.~Tonero, ``{New physics and signal-background interference in associated $pp\to HZ$ production},'' \href{http://dx.doi.org/10.1209/0295-5075/114/31001}{{\em EPL} {\bfseries 114} no.~3, (2016) 31001}, \href{http://arxiv.org/abs/1603.05304}{{\ttfamily arXiv:1603.05304 [hep-ph]}}.

\bibitem{BUCHMULLER1986621}
W.~Buchm{\"u}ller and D.~Wyler, ``Effective lagrangian analysis of new interactions and flavour conservation,'' \href{http://dx.doi.org/https://doi.org/10.1016/0550-3213(86)90262-2}{{\em Nuclear Physics B} {\bfseries 268} no.~3, (1986) 621--653}. \url{https://www.sciencedirect.com/science/article/pii/0550321386902622}.

\bibitem{Grzadkowski:2010es}
B.~Grzadkowski, M.~Iskrzynski, M.~Misiak, and J.~Rosiek, ``{Dimension-Six Terms in the Standard Model Lagrangian},'' \href{http://dx.doi.org/10.1007/JHEP10(2010)085}{{\em JHEP} {\bfseries 10} (2010) 085}, \href{http://arxiv.org/abs/1008.4884}{{\ttfamily arXiv:1008.4884 [hep-ph]}}.

\bibitem{Brivio:2017vri}
I.~Brivio and M.~Trott, ``{The Standard Model as an Effective Field Theory},'' \href{http://dx.doi.org/10.1016/j.physrep.2018.11.002}{{\em Phys. Rept.} {\bfseries 793} (2019) 1--98}, \href{http://arxiv.org/abs/1706.08945}{{\ttfamily arXiv:1706.08945 [hep-ph]}}.

\bibitem{Isidori:2023pyp}
G.~Isidori, F.~Wilsch, and D.~Wyler, ``{The standard model effective field theory at work},'' \href{http://dx.doi.org/10.1103/RevModPhys.96.015006}{{\em Rev. Mod. Phys.} {\bfseries 96} no.~1, (2024) 015006}, \href{http://arxiv.org/abs/2303.16922}{{\ttfamily arXiv:2303.16922 [hep-ph]}}.

\bibitem{BessidskaiaBylund:2016jvp}
O.~Bessidskaia~Bylund, F.~Maltoni, I.~Tsinikos, E.~Vryonidou, and C.~Zhang, ``{Probing top quark neutral couplings in the Standard Model Effective Field Theory at NLO in QCD},'' \href{http://dx.doi.org/10.1007/JHEP05(2016)052}{{\em JHEP} {\bfseries 05} (2016) 052}, \href{http://arxiv.org/abs/1601.08193}{{\ttfamily arXiv:1601.08193 [hep-ph]}}.

\bibitem{Gauld:2023gtb}
R.~Gauld, U.~Haisch, and L.~Schnell, ``{SMEFT at NNLO+PS: Vh production},'' \href{http://dx.doi.org/10.1007/JHEP01(2024)192}{{\em JHEP} {\bfseries 01} (2024) 192}, \href{http://arxiv.org/abs/2311.06107}{{\ttfamily arXiv:2311.06107 [hep-ph]}}.

\bibitem{Alioli:2018ljm}
S.~Alioli, W.~Dekens, M.~Girard, and E.~Mereghetti, ``{NLO QCD corrections to SM-EFT dilepton and electroweak Higgs boson production, matched to parton shower in POWHEG},'' \href{http://dx.doi.org/10.1007/JHEP08(2018)205}{{\em JHEP} {\bfseries 08} (2018) 205}, \href{http://arxiv.org/abs/1804.07407}{{\ttfamily arXiv:1804.07407 [hep-ph]}}.

\bibitem{Rossia:2023hen}
A.~Rossia, M.~Thomas, and E.~Vryonidou, ``{Diboson production in the SMEFT from gluon fusion},'' \href{http://dx.doi.org/10.1007/JHEP11(2023)132}{{\em JHEP} {\bfseries 11} (2023) 132}, \href{http://arxiv.org/abs/2306.09963}{{\ttfamily arXiv:2306.09963 [hep-ph]}}.

\bibitem{Rossia:2024rfo}
A.~N. Rossia and E.~Vryonidou, ``{CP-odd effects at NLO in SMEFT WH and ZH production},'' \href{http://dx.doi.org/10.1007/JHEP11(2024)142}{{\em JHEP} {\bfseries 11} (2024) 142}, \href{http://arxiv.org/abs/2409.00168}{{\ttfamily arXiv:2409.00168 [hep-ph]}}.

\bibitem{Dedes:2023zws}
A.~Dedes, J.~Rosiek, M.~Ryczkowski, K.~Suxho, and L.~Trifyllis, ``{SmeftFR v3 {\textendash} Feynman rules generator for the Standard Model Effective Field Theory},'' \href{http://dx.doi.org/10.1016/j.cpc.2023.108943}{{\em Comput. Phys. Commun.} {\bfseries 294} (2024) 108943}, \href{http://arxiv.org/abs/2302.01353}{{\ttfamily arXiv:2302.01353 [hep-ph]}}.

\bibitem{Arzt:1993gz}
C.~Arzt, ``{Reduced effective Lagrangians},'' \href{http://dx.doi.org/10.1016/0370-2693(94)01419-D}{{\em Phys. Lett. B} {\bfseries 342} (1995) 189--195}, \href{http://arxiv.org/abs/hep-ph/9304230}{{\ttfamily arXiv:hep-ph/9304230}}.

\bibitem{Arzt:1994gp}
C.~Arzt, M.~B. Einhorn, and J.~Wudka, ``{Patterns of deviation from the standard model},'' \href{http://dx.doi.org/10.1016/0550-3213(94)00336-D}{{\em Nucl. Phys. B} {\bfseries 433} (1995) 41--66}, \href{http://arxiv.org/abs/hep-ph/9405214}{{\ttfamily arXiv:hep-ph/9405214}}.

\bibitem{Einhorn:2013kja}
M.~B. Einhorn and J.~Wudka, ``{The Bases of Effective Field Theories},'' \href{http://dx.doi.org/10.1016/j.nuclphysb.2013.08.023}{{\em Nucl. Phys. B} {\bfseries 876} (2013) 556--574}, \href{http://arxiv.org/abs/1307.0478}{{\ttfamily arXiv:1307.0478 [hep-ph]}}.

\bibitem{Buchalla:2022vjp}
G.~Buchalla, G.~Heinrich, C.~M{\"u}ller-Salditt, and F.~Pandler, ``{Loop counting matters in SMEFT},'' \href{http://dx.doi.org/10.21468/SciPostPhys.15.3.088}{{\em SciPost Phys.} {\bfseries 15} no.~3, (2023) 088}, \href{http://arxiv.org/abs/2204.11808}{{\ttfamily arXiv:2204.11808 [hep-ph]}}.

\bibitem{DiNoi:2023ygk}
S.~Di~Noi, R.~Gr{\"o}ber, G.~Heinrich, J.~Lang, and M.~Vitti, ``{$\gamma_5$ schemes and the interplay of SMEFT operators in the Higgs-gluon coupling},'' \href{http://dx.doi.org/10.1103/PhysRevD.109.095024}{{\em Phys. Rev. D} {\bfseries 109} no.~9, (2024) 095024}, \href{http://arxiv.org/abs/2310.18221}{{\ttfamily arXiv:2310.18221 [hep-ph]}}.

\bibitem{Heinrich:2023rsd}
G.~Heinrich and J.~Lang, ``{Combining chromomagnetic and four-fermion operators with leading SMEFT operators for $gg \to hh$ at NLO QCD},'' \href{http://dx.doi.org/10.1007/JHEP05(2024)121}{{\em JHEP} {\bfseries 05} (2024) 121}, \href{http://arxiv.org/abs/2311.15004}{{\ttfamily arXiv:2311.15004 [hep-ph]}}.

\bibitem{Dedes:2017zog}
A.~Dedes, W.~Materkowska, M.~Paraskevas, J.~Rosiek, and K.~Suxho, ``{Feynman rules for the Standard Model Effective Field Theory in R$_{\xi}$-gauges},'' \href{http://dx.doi.org/10.1007/JHEP06(2017)143}{{\em JHEP} {\bfseries 06} (2017) 143}, \href{http://arxiv.org/abs/1704.03888}{{\ttfamily arXiv:1704.03888 [hep-ph]}}.

\bibitem{Degrassi:2011vq}
G.~Degrassi, S.~Di~Vita, and P.~Slavich, ``{NLO QCD corrections to pseudoscalar Higgs production in the MSSM},'' \href{http://dx.doi.org/10.1007/JHEP08(2011)128}{{\em JHEP} {\bfseries 08} (2011) 128}, \href{http://arxiv.org/abs/1107.0914}{{\ttfamily arXiv:1107.0914 [hep-ph]}}.

\bibitem{Larin:1993tq}
S.~A. Larin, ``{The Renormalization of the axial anomaly in dimensional regularization},'' \href{http://dx.doi.org/10.1016/0370-2693(93)90053-K}{{\em Phys. Lett. B} {\bfseries 303} (1993) 113--118}, \href{http://arxiv.org/abs/hep-ph/9302240}{{\ttfamily arXiv:hep-ph/9302240}}.

\bibitem{Kreimer:1989ke}
D.~Kreimer, ``{The $\gamma$(5) Problem and Anomalies: A Clifford Algebra Approach},'' \href{http://dx.doi.org/10.1016/0370-2693(90)90461-E}{{\em Phys. Lett. B} {\bfseries 237} (1990) 59--62}.

\bibitem{Korner:1991sx}
J.~G. Korner, D.~Kreimer, and K.~Schilcher, ``{A Practicable gamma(5) scheme in dimensional regularization},'' \href{http://dx.doi.org/10.1007/BF01559471}{{\em Z. Phys. C} {\bfseries 54} (1992) 503--512}.

\bibitem{THOOFT1972189}
G.~{'t Hooft} and M.~Veltman, ``Regularization and renormalization of gauge fields,'' \href{http://dx.doi.org/https://doi.org/10.1016/0550-3213(72)90279-9}{{\em Nuclear Physics B} {\bfseries 44} no.~1, (1972) 189--213}. \url{https://www.sciencedirect.com/science/article/pii/0550321372902799}.

\bibitem{Breitenlohner:1977hr}
P.~Breitenlohner and D.~Maison, ``{Dimensional Renormalization and the Action Principle},'' \href{http://dx.doi.org/10.1007/BF01609069}{{\em Commun. Math. Phys.} {\bfseries 52} (1977) 11--38}.

\bibitem{Born:2026xkr}
L.~Born, J.~Fuentes-Mart{\'\i}n, and A.~E. Thomsen, ``{Next-to-leading order running in the SMEFT},'' \href{http://dx.doi.org/10.1007/JHEP09(2026)106}{{\em JHEP} {\bfseries 09} (2026) 106}, \href{http://arxiv.org/abs/2601.19974}{{\ttfamily arXiv:2601.19974 [hep-ph]}}.

\bibitem{Ahmed:2020kme}
T.~Ahmed, W.~Bernreuther, L.~Chen, and M.~Czakon, ``{Polarized $q \bar{q} \rightarrow Z +$Higgs amplitudes at two loops in QCD: the interplay between vector and axial vector form factors and a pitfall in applying a non-anticommuting $\gamma_5$},'' \href{http://dx.doi.org/10.1007/JHEP07(2020)159}{{\em JHEP} {\bfseries 07} (2020) 159}, \href{http://arxiv.org/abs/2004.13753}{{\ttfamily arXiv:2004.13753 [hep-ph]}}.

\bibitem{Hahn:2000kx}
T.~Hahn, ``{Generating Feynman diagrams and amplitudes with FeynArts 3},'' \href{http://dx.doi.org/10.1016/S0010-4655(01)00290-9}{{\em Comput. Phys. Commun.} {\bfseries 140} (2001) 418--431}, \href{http://arxiv.org/abs/hep-ph/0012260}{{\ttfamily arXiv:hep-ph/0012260}}.

\bibitem{Mertig:1990an}
R.~Mertig, M.~Bohm, and A.~Denner, ``{FEYN CALC: Computer algebraic calculation of Feynman amplitudes},'' \href{http://dx.doi.org/10.1016/0010-4655(91)90130-D}{{\em Comput. Phys. Commun.} {\bfseries 64} (1991) 345--359}.

\bibitem{Shtabovenko:2016sxi}
V.~Shtabovenko, R.~Mertig, and F.~Orellana, ``{New Developments in FeynCalc 9.0},'' \href{http://dx.doi.org/10.1016/j.cpc.2016.06.008}{{\em Comput. Phys. Commun.} {\bfseries 207} (2016) 432--444}, \href{http://arxiv.org/abs/1601.01167}{{\ttfamily arXiv:1601.01167 [hep-ph]}}.

\bibitem{Shtabovenko:2020gxv}
V.~Shtabovenko, R.~Mertig, and F.~Orellana, ``{FeynCalc 9.3: New features and improvements},'' \href{http://dx.doi.org/10.1016/j.cpc.2020.107478}{{\em Comput. Phys. Commun.} {\bfseries 256} (2020) 107478}, \href{http://arxiv.org/abs/2001.04407}{{\ttfamily arXiv:2001.04407 [hep-ph]}}.

\bibitem{Shtabovenko:2023idz}
V.~Shtabovenko, R.~Mertig, and F.~Orellana, ``{FeynCalc 10: Do multiloop integrals dream of computer codes?},'' \href{http://dx.doi.org/10.1016/j.cpc.2024.109357}{{\em Comput. Phys. Commun.} {\bfseries 306} (2025) 109357}, \href{http://arxiv.org/abs/2312.14089}{{\ttfamily arXiv:2312.14089 [hep-ph]}}.

\bibitem{Aglietti:2006tp}
U.~Aglietti, R.~Bonciani, G.~Degrassi, and A.~Vicini, ``{Analytic Results for Virtual QCD Corrections to Higgs Production and Decay},'' \href{http://dx.doi.org/10.1088/1126-6708/2007/01/021}{{\em JHEP} {\bfseries 01} (2007) 021}, \href{http://arxiv.org/abs/hep-ph/0611266}{{\ttfamily arXiv:hep-ph/0611266}}.

\bibitem{Bagnaschi:2011tu}
E.~Bagnaschi, G.~Degrassi, P.~Slavich, and A.~Vicini, ``{Higgs production via gluon fusion in the POWHEG approach in the SM and in the MSSM},'' \href{http://dx.doi.org/10.1007/JHEP02(2012)088}{{\em JHEP} {\bfseries 02} (2012) 088}, \href{http://arxiv.org/abs/1111.2854}{{\ttfamily arXiv:1111.2854 [hep-ph]}}.

\bibitem{Buehler:2011ev}
S.~Buehler and C.~Duhr, ``{CHAPLIN - Complex Harmonic Polylogarithms in Fortran},'' \href{http://dx.doi.org/10.1016/j.cpc.2014.05.022}{{\em Comput. Phys. Commun.} {\bfseries 185} (2014) 2703--2713}, \href{http://arxiv.org/abs/1106.5739}{{\ttfamily arXiv:1106.5739 [hep-ph]}}.

\bibitem{Naterop:2019xaf}
L.~Naterop, A.~Signer, and Y.~Ulrich, ``{handyG {\textemdash}Rapid numerical evaluation of generalised polylogarithms in Fortran},'' \href{http://dx.doi.org/10.1016/j.cpc.2020.107165}{{\em Comput. Phys. Commun.} {\bfseries 253} (2020) 107165}, \href{http://arxiv.org/abs/1909.01656}{{\ttfamily arXiv:1909.01656 [hep-ph]}}.

\bibitem{Bonciani:2018uvv}
R.~Bonciani, G.~Degrassi, P.~P. Giardino, and R.~Gr{\"o}ber, ``{A Numerical Routine for the Crossed Vertex Diagram with a Massive-Particle Loop},'' \href{http://dx.doi.org/10.1016/j.cpc.2019.03.014}{{\em Comput. Phys. Commun.} {\bfseries 241} (2019) 122--131}, \href{http://arxiv.org/abs/1812.02698}{{\ttfamily arXiv:1812.02698 [hep-ph]}}.

\bibitem{Braun:2025afl}
J.~Braun, B.~Campillo~Aveleira, G.~Heinrich, M.~H{\"o}fer, S.~P. Jones, M.~Kerner, J.~Lang, and V.~Magerya, ``{One-loop calculations in effective field theories with GoSam-3.0},'' \href{http://dx.doi.org/10.21468/SciPostPhysCodeb.62}{{\em SciPost Phys. Codeb.} {\bfseries 62} (2026) 1}, \href{http://arxiv.org/abs/2507.23549}{{\ttfamily arXiv:2507.23549 [hep-ph]}}.

\bibitem{Degrande:2011ua}
C.~Degrande, C.~Duhr, B.~Fuks, D.~Grellscheid, O.~Mattelaer, and T.~Reiter, ``{UFO - The Universal FeynRules Output},'' \href{http://dx.doi.org/10.1016/j.cpc.2012.01.022}{{\em Comput. Phys. Commun.} {\bfseries 183} (2012) 1201--1214}, \href{http://arxiv.org/abs/1108.2040}{{\ttfamily arXiv:1108.2040 [hep-ph]}}.

\bibitem{Darme:2023jdn}
L.~Darm{\'e} {\em et~al.}, ``{UFO 2.0: the {\textquoteleft}Universal Feynman Output{\textquoteright} format},'' \href{http://dx.doi.org/10.1140/epjc/s10052-023-11780-9}{{\em Eur. Phys. J. C} {\bfseries 83} no.~7, (2023) 631}, \href{http://arxiv.org/abs/2304.09883}{{\ttfamily arXiv:2304.09883 [hep-ph]}}.

\bibitem{Alioli:2013nda}
S.~Alioli {\em et~al.}, ``{Update of the Binoth Les Houches Accord for a standard interface between Monte Carlo tools and one-loop programs},'' \href{http://dx.doi.org/10.1016/j.cpc.2013.10.020}{{\em Comput. Phys. Commun.} {\bfseries 185} (2014) 560--571}, \href{http://arxiv.org/abs/1308.3462}{{\ttfamily arXiv:1308.3462 [hep-ph]}}.

\bibitem{Marquard:2016dcn}
P.~Marquard, A.~V. Smirnov, V.~A. Smirnov, M.~Steinhauser, and D.~Wellmann, ``{$\overline{\rm MS}$-on-shell quark mass relation up to four loops in QCD and a general SU$(N)$ gauge group},'' \href{http://dx.doi.org/10.1103/PhysRevD.94.074025}{{\em Phys. Rev. D} {\bfseries 94} no.~7, (2016) 074025}, \href{http://arxiv.org/abs/1606.06754}{{\ttfamily arXiv:1606.06754 [hep-ph]}}.

\bibitem{Schmidt:2012az}
B.~Schmidt and M.~Steinhauser, ``{CRunDec: a C++ package for running and decoupling of the strong coupling and quark masses},'' \href{http://dx.doi.org/10.1016/j.cpc.2012.03.023}{{\em Comput. Phys. Commun.} {\bfseries 183} (2012) 1845--1848}, \href{http://arxiv.org/abs/1201.6149}{{\ttfamily arXiv:1201.6149 [hep-ph]}}.

\bibitem{Herren:2017osy}
F.~Herren and M.~Steinhauser, ``{Version 3 of RunDec and CRunDec},'' \href{http://dx.doi.org/10.1016/j.cpc.2017.11.014}{{\em Comput. Phys. Commun.} {\bfseries 224} (2018) 333--345}, \href{http://arxiv.org/abs/1703.03751}{{\ttfamily arXiv:1703.03751 [hep-ph]}}.

\bibitem{Buckley:2014ana}
A.~Buckley, J.~Ferrando, S.~Lloyd, K.~Nordstr{\"o}m, B.~Page, M.~R{\"u}fenacht, M.~Sch{\"o}nherr, and G.~Watt, ``{LHAPDF6: parton density access in the LHC precision era},'' \href{http://dx.doi.org/10.1140/epjc/s10052-015-3318-8}{{\em Eur. Phys. J. C} {\bfseries 75} (2015) 132}, \href{http://arxiv.org/abs/1412.7420}{{\ttfamily arXiv:1412.7420 [hep-ph]}}.

\bibitem{PDF4LHCWorkingGroup:2022cjn}
{\bfseries PDF4LHC Working Group} Collaboration, R.~D. Ball {\em et~al.}, ``{The PDF4LHC21 combination of global PDF fits for the LHC Run III},'' \href{http://dx.doi.org/10.1088/1361-6471/ac7216}{{\em J. Phys. G} {\bfseries 49} no.~8, (2022) 080501}, \href{http://arxiv.org/abs/2203.05506}{{\ttfamily arXiv:2203.05506 [hep-ph]}}.

\bibitem{terHoeve:2025gey}
J.~ter Hoeve, L.~Mantani, J.~Rojo, A.~N. Rossia, and E.~Vryonidou, ``{Connecting scales: RGE effects in the SMEFT at the LHC and future colliders},'' \href{http://dx.doi.org/10.1007/JHEP06(2025)125}{{\em JHEP} {\bfseries 06} (2025) 125}, \href{http://arxiv.org/abs/2502.20453}{{\ttfamily arXiv:2502.20453 [hep-ph]}}.

\bibitem{Hespel:2015zea}
B.~Hespel, F.~Maltoni, and E.~Vryonidou, ``{Higgs and Z boson associated production via gluon fusion in the SM and the 2HDM},'' \href{http://dx.doi.org/10.1007/JHEP06(2015)065}{{\em JHEP} {\bfseries 06} (2015) 065}, \href{http://arxiv.org/abs/1503.01656}{{\ttfamily arXiv:1503.01656 [hep-ph]}}.

\end{thebibliography}\endgroup
\end{document}